\documentclass[twocolumn]{aastex7}

\usepackage{gensymb}

\begin{document}

\title{Shine Bright Like a Sub-Neptune: Explaining GJ 1214 b's High Bond Albedo with Coupled Aerosol Microphysics and the Reflected Light Phase Integral}
\shorttitle{Shine Bright Like a Sub-Neptune}

\author[orcid=0000-0001-5909-4433,sname='Nagpal']{Vighnesh Nagpal}
\altaffiliation{NSF Graduate Research Fellow}
\affiliation{Department of Astronomy \& Astrophysics, the University of Chicago}
\email[show]{vnagpal@uchicago.edu}  

\author[orcid=0000-0001-8342-1895, sname='Steinrueck']{Maria E. Steinrueck} 
\altaffiliation{51 Pegasi b Fellow}
\affiliation{Department of Astronomy \& Astrophysics, the University of Chicago}
\email{fakeemail2@google.com}

\author[orcid=0000-0002-4250-0957, sname='Powell']{Diana Powell}
\affiliation{Department of Astronomy \& Astrophysics, the University of Chicago}
\email{fakeemail3@google.com}

\author[orcid=0000-0002-8518-9601, sname='Gao']{Peter Gao}
\affiliation{Earth \& Planets Laboratory, Carnegie Institution for Science, 5241 Broad Branch Road NW, Washington, DC 20015, USA}
\email{fakeemail3@google.com}

\author[orcid=0000-0002-2875-917X, sname='Piaulet-Ghorayeb']{Caroline Piaulet-Ghorayeb}
\altaffiliation{51 Pegasi b Fellow}
\affiliation{Department of Astronomy \& Astrophysics, the University of Chicago}
\email{fakeemail3@google.com}

\author[orcid=0000-0003-1240-6844, sname='Batalha']{Natasha E. Batalha}
\affiliation{NASA Ames Research Center}
\email{natasha.e.batalha@nasa.gov}

% \author[orcid=0000-0001-5909-4433,sname='Nagpal']{Vighnesh Nagpal}
% \altaffiliation{NSF Graduate Research Fellow}
% \affiliation{Department of Astronomy \& Astrophysics, the University of Chicago}

% \author[orcid=0000-0001-5909-4433,sname='Steinrueck']{Maria Steinrueck}
% \affiliation{Department of Astronomy \& Astrophysics, the University of Chicago}

\begin{abstract}

The elevated Bond albedo and flat panchromatic transmission spectrum of the benchmark sub-Neptune GJ 1214 b present a challenge that aerosol models have struggled to simultaneously explain. Here, we study how microphysical clouds, hazes, and their interactions shape the reflected light of warm sub-Neptunes, using a grid of coupled cloud-haze \texttt{CARMA} simulations spanning a wide range of metallicities, haze production rates, vertical mixing strengths, and cloud-haze interaction strengths. Weak vertical mixing promotes haze coagulative growth to large particle sizes, producing higher single scattering albedos that elevate the near-infrared geometric albedo. We demonstrate that the phase integral $q$ --- which relates the geometric and spherical albedos and is often neglected --- reaches $q \gtrsim 1.5$ across aerosol-rich sub-Neptune atmospheres in our grid; neglecting it systematically underestimates the Bond albedo. Accounting for $q$, we show that GJ 1214 b's observed Bond albedo of $\sim$0.45 is reproducible with standard Titan-like tholin optical properties --- without invoking a `maximally-reflective' haze --- for $3000 \times$ solar metallicity atmospheres with moderately weak vertical mixing and haze production rates of $10^{-11}$--$10^{-10}$ g cm$^{-2}$ s$^{-1}$, though in general the Bond albedo does favor hazes that scatter efficiently near 1 µm, where the host star's emission peaks. For the same reason, cloud-haze interactions, which mainly elevate the optical geometric albedo, are sub-dominant for GJ 1214 b. The models simultaneously fit GJ 1214 b's panchromatic transmission spectrum, strengthening the case for an extremely metal-rich atmosphere and highlighting the importance of aerosol microphysics for interpreting sub-Neptune observations.

\end{abstract}

% \keywords{\uat{Galaxies}{573} --- \uat{Cosmology}{343} --- \uat{High Energy astrophysics}{739} --- \uat{Interstellar medium}{847} --- \uat{Stellar astronomy}{1583} --- \uat{Solar physics}{1476}}


\section{Introduction} 

More than a decade since sub-Neptunes were revealed to be the most common short-period planets in the galaxy, their diversity and fundamental properties are still coming into focus. While JWST has significantly advanced our ability to characterize exoplanet atmospheres, inferring the atmospheric composition of sub-Neptunes from transmission spectroscopy remains hampered by abundant feature-attenuating aerosols \citep[e.g. ][]{gao23,wallack_toi836c, teske_toi776c, schlawin_24_gj1214b, ahrer_escaping_2025, wallack_hd15337}. Perhaps no planet better exemplifies this than the prototypical sub-Neptune GJ 1214 b \citep{charbonneau_gj1214b}, for which
Hubble/WFC3 observations revealed an exquisitely flat (to within 100 ppm) transmission spectrum, requiring a thick layer of high-altitude aerosols to account for the absence of molecular absorption features \citep{kreidberg_clouds}. While the physical nature and diversity of these aerosols remain unconstrained, condensate clouds and photochemical hazes emerged as leading candidates.  Numerous theoretical studies have explored these hypotheses in detail \citep[e.g.][]{morley_gj1214,kawashima_2018, gao_benneke, ohno_okuzumi_ccn_density, ohno_aggregates}, albeit often in isolation from one another.

Years later, the advent of JWST has brought about two key observational advancements in our understanding of GJ~1214 b. \cite{kempton_miri} observed a phase curve with JWST/MIRI, measuring GJ 1214 b's thermal emission as a function of planetary longitude, revealing a planet substantially cooler than the zero-albedo equilibrium temperature across nearly all longitudes---implying a surprisingly elevated Bond albedo of $0.51\pm0.06$, which remained high even with subsequent reanalysis \citep[$0.43\pm0.11$;][]{Malsky_2025}. Within the photochemical haze framework, \citet{kempton_miri} used a set of General Circulation Models (GCMs) with radiatively active photochemical hazes (see also \citet{maria_sn_hazes}) to infer an exceptionally metal-rich ($>100$x solar metallicity, with a preference for even higher values) and hazy atmosphere. Independently, high metallicities ($>1000$x solar) and haze production rates $>10^{-10}$ g cm$^{-2}$ s$^{-1}$ were inferred by a companion study analyzing the MIRI/LRS transmission spectrum \citep{gao23}. The subsequent addition of NIRSpec/G395H data \citep{ohno_24_gj1214b, schlawin_24_gj1214b} also favored such high metallicities while yielding even more stringent constraints on the haze production rate of $>10^{-8}$ g cm$^{-2}$ s$^{-1}$. Such high haze production rates challenge current photochemical models, which typically predict values between $10^{-10}$ and $10^{-12}$ g cm$^{-2}$ s$^{-1}$ \citep[e.g.][]{kawashima_2018, kawashima_ikoma_2019, lavvas_2019, lavvas2024, ohno_24_gj1214b}---a discrepancy of multiple orders of magnitude.

The photochemical haze hypothesis appears further challenged by the high Bond albedo of GJ 1214 b. Commonly considered haze compositions such as Titan-like tholins and hydrocarbon soots \citep[e.g.][]{morley_thermal_emission_2015} are thought to be too absorbing to explain the observed day-night contrast and elevated albedo, motivating \cite{kempton_miri} to postulate a `maximally-reflective haze' with near-unity single scattering albedo across all wavelengths. Whether such hazes exist remains unknown, although diamond \citep{ohno_diamond} and sulfur hazes \citep[S$_8$, ][]{gao_sulfur_haze} present intriguing possibilities. Regardless, a systematic study of reflected-light spectra from realistic haze particle size distributions is needed to better understand how hazes  affect the albedos of sub-Neptunes such as GJ 1214 b.  

For condensate clouds, KCl and ZnS (along with other sulfides like Na$_2$S) were initially proposed as likely species on GJ 1214 b \citep[e.g.][]{ackerman_marley,eliza_gj1214_2012,Morley, morley_gj1214}. Early GCM studies \citep{charnay_inhomogeneous_high_clouds} showed that high-altitude clouds consistent with Hubble/WFC3 data could form if particle radii were $\sim 0.5 \mu$m, but without cloud microphysics could not assess formation from first principles. Later microphysical models \citep{gao_benneke} found ZnS clouds to be strongly suppressed due to high surface energy, leaving KCl as the leading candidate. However, KCl clouds were also found to form thick, compact layers too deep to match observations \citep{ohno_okuzumi_ccn_density, gao_benneke}, casting doubt on clouds as the dominant driver of GJ 1214 b’s properties.

The high Bond albedo observed by JWST motivates revisiting this picture, since KCl has a near-unity single-scattering albedo over a wide wavelength range. If KCl clouds can form or be transported to higher altitudes than previously predicted, they may help explain the elevated albedo. Additionally, cloud–haze interactions—such as heterogeneous nucleation of KCl on high-altitude hazes—could enhance cloud formation aloft and produce multi–scale-height variations in transmission spectra across a range of metallicities, haze production rates, and vertical mixing strengths. However, the effect of cloud-haze interactions \citep[e.g.][]{mang_waterclouds_meteoritic_dust, lavvas2024, lavvas_k218b, Nagpal2026} on reflected-light spectra is as-yet unknown. Nevertheless, our results suggest that cloud–haze interactions are unlikely to be the primary driver of GJ 1214 b’s elevated albedo; instead, we find that the high albedo is more naturally explained by haze particles undergoing efficient coagulative growth due to relatively weak vertical mixing. 

In this work, we present a systematic analysis of how microphysical clouds, hazes, and their interactions affect the reflected light spectra of warm sub-Neptunes like GJ 1214 b. We begin by describing the essential aerosol microphysics and our bin-scheme simulation setup in Section \ref{sec:modelling}, followed by predictions for particle size distributions and geometric albedo spectra in Section \ref{section_size_dist_geometric_albedo}. In Section \ref{bond_albedo_section}, we calculate Bond albedos across our model grid---emphasizing the importance of accounting for the \textit{phase integral}---and identify the conditions necessary to explain the value measured for GJ 1214 b. We then place these results in the context of GJ 1214 b's panchromatic transmission spectrum and discuss implications for sub-Neptunes more broadly in  Section \ref{sec:discussion}, before concluding in Section \ref{sec:conclusions}.

\section{Background and Model Setup} \label{sec:modelling}

To assess how clouds, hazes, and their interactions manifest on GJ 1214 b and affect its observables, we use an updated \texttt{CARMA} framework to run bin-scheme microphysical models incorporating cloud formation, haze evolution, and cloud-haze interactions via heterogeneous nucleation. Following previous work showing KCl to be the dominant cloud species on GJ 1214 b \citep[e.g.,][]{gao_benneke}, we consider only this species here. We provide a high-level summary of the relevant microphysics below, referring the reader to \citet{wolf_carmapy} and our companion paper \citep{Nagpal2026} for further detail.

\subsection{Atmospheric Model Setup and Simulation Grid} \label{grid_setup}

\begin{figure*}
    \centering
    \includegraphics[width=1.0\linewidth]{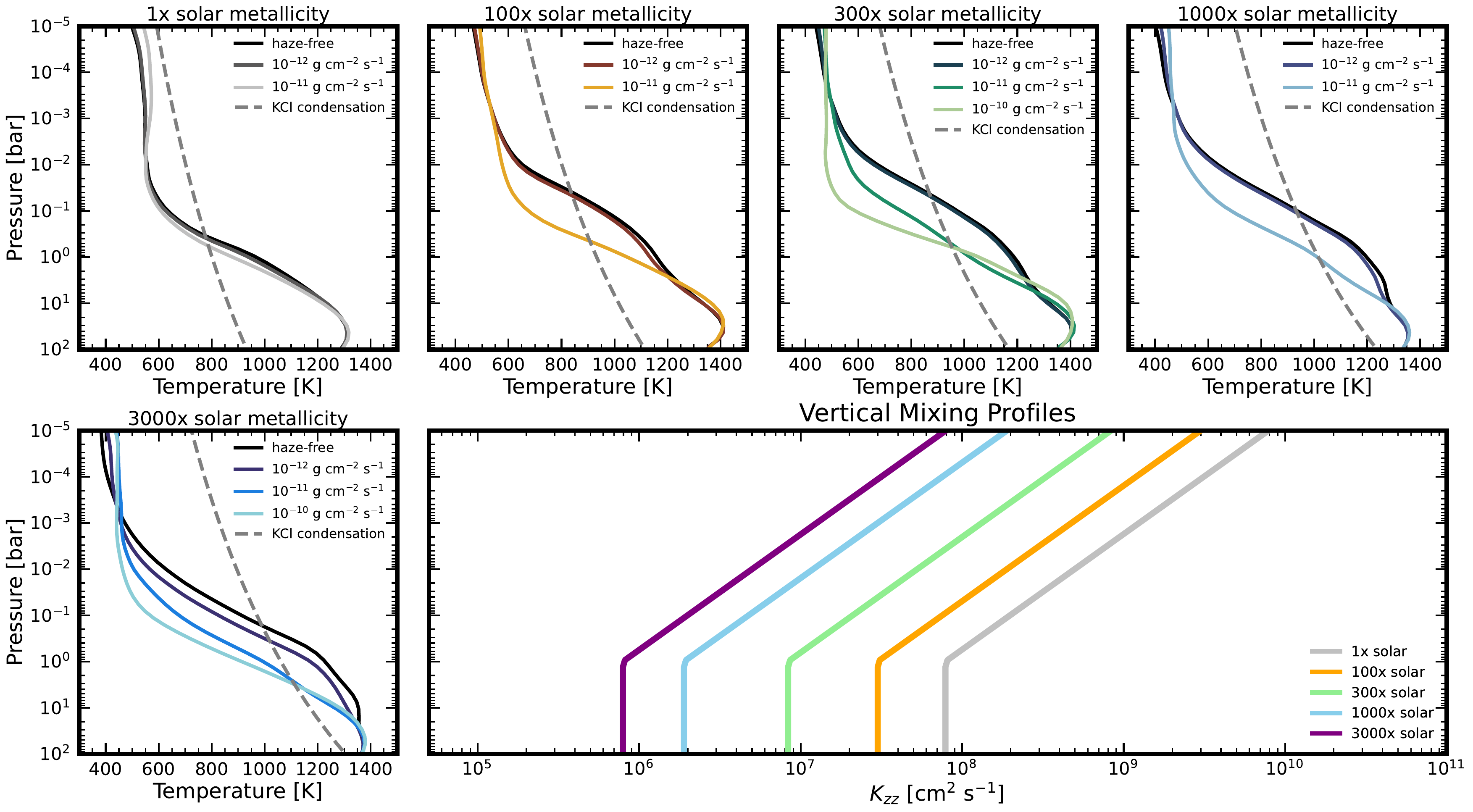}
    \caption{Pressure-Temperature (P-T) and vertical mixing ($K_{zz}$) profiles used for our \texttt{CARMA} simulations. \textit{Square Panels}: P-T profiles used for our simulations, with one panel for each metallicity. These were calculated from the grid of GJ 1214 b GCMs from \citet{maria_sn_hazes}, who also found that for haze production rates $\geq10^{-12} \text{g cm}^{-2} \text{s}^{-1}$ (colored lines) haze radiative feedback is strong enough to appreciably alter the planet's P-T profile relative to the haze-free expectations (black lines). For haze production rates $\leq 10^{-13} \text{g cm}^{-2}\text{s}^{-1}$, our simulations use the haze-free T-P profiles since hazes have a negligible impact on the overall temperature-pressure structure. On each panel, we also show the KCl condensation curve (grey dashed lines) for the corresponding metallicity. \textit{Bottom-right}: The fiducial (1$\times K_{zz}$) vertical mixing profiles used. }
    \label{fig:tp+mixing}
\end{figure*}

Each microphysical simulation is initialized with prescribed pressure–temperature (P–T) and vertical mixing profiles that define the background atmospheric state. The P-T profiles are computed by averaging GCM output from \cite{maria_sn_hazes} across all longitudes and $\pm 20^{\circ}$ of the equator. For haze production rates $\leq 10^{-13}$ g cm$^{-2}$ s$^{-1}$, we adopt the haze-free P-T profile, since \cite{maria_sn_hazes} find that haze radiative feedback only significantly affects the P-T profile for rates $\geq 10^{-12}$ g cm$^{-2}$ s$^{-1}$. Figure \ref{fig:tp+mixing} shows these P-T profiles alongside the vertical mixing profiles, parametrized by the eddy diffusion coefficient $K_{zz}$, used in our simulation grid. The strength of vertical mixing in exoplanetary atmospheres is poorly constrained; GCM-derived estimates of $K_{zz}$ --- itself an imperfect approximation --- are subject to multiple order-of-magnitude uncertainties. We therefore consider three levels of vertical mixing strength: a fiducial $K_{zz}$ profile for each metallicity, along with $0.1\times$ and $10\times$ scaled profiles. \footnote{We additionally run a set of 100$\times$ $K_{zz}$ simulations across all contact angles for the cases with 3000$\times$ solar metallicity and haze production rates of $10^{-12}$, $10^{-11}$, and $10^{-10}$ g cm$^{-2}$ s$^{-1}$.}

We parameterize $K_{zz}$ as a power-law function of pressure,
\begin{equation} \label{Kzz_equation}
    K_{zz} = K_{zz,0} \, \left(\frac{P}{1 \text{ bar}}\right)^{-0.4},
\end{equation}
following the form used in \cite{gao23}, with the pressure exponent of $-0.4$ adopted from \citet{charnay_mixing}. The reference value $K_{zz,0}$ is set individually for each simulation and is normalized relative to the haze-free, 100$\times$ solar metallicity case via
\begin{equation}
    K_{zz,0} = 3\times 10^7 \left( \frac{H}{H_{100}} \right)^2 \text{cm}^2\text{s}^{-1},
\end{equation}
where $H$ is the pressure scale height at 1 bar for the simulation in question and $H_{100}$ is the corresponding scale height for the 100$\times$ solar haze-free reference model. This scaling is chosen to keep the mixing timescale ($\sim H^2/K_{zz}$) approximately constant across simulations, ensuring that vertical transport remains comparable even as the atmospheric scale height varies substantially with metallicity. At pressures exceeding 1 bar, $K_{zz}$ is held constant at $K_{zz,0}$. The profiles thus created are shown in Figure \ref{fig:tp+mixing}. 

To map out how heterogeneous nucleation affects aerosol distributions across the full range of cloud-haze interaction strengths, we run simulations across contact angles from near $180^{\circ}$ to near $0^{\circ}$. We also span many orders of magnitude in haze production rate ($10^{-15}$--$10^{-10}$ g cm$^{-2}$ s$^{-1}$, plus a haze-free case), reflecting both the substantial uncertainty in this quantity and the need to characterize cloud-haze interactions across the continuum from nearly haze-free to extremely hazy atmospheres.\footnote{We additionally run a set of simulations with haze production rates of $10^{-9}$ and $10^{-8}$ g cm$^{-2}$ s$^{-1}$ for the 3000$\times$ solar metallicity case, at contact angles of 0.3$^{\circ}$, 25.8$^{\circ}$, and 179.7$^{\circ}$ and all three $K_{zz}$ profiles (Section~\ref{sec:haze_production}).} Finally, we explore metallicities from $1\times$ to $3000\times$ solar to encapsulate the diversity of metal enrichment observed in sub-Neptune atmospheres to date \citep[e.g.][]{davenport_toi421, caroline_steam, roy_diversity, madhusudhan_review}. All grid parameters and tested values are summarized in Table \ref{model_parameters}.

\begin{deluxetable}{ll}
\label{model_parameters}
\tablecaption{Model Parameter Space\label{tab:parameter_space}}
\tablehead{
\colhead{Parameter} & \colhead{Values}
}
\startdata
Metallicity [$\times$ solar] &
1, 100, 300, 1000, 3000 \\
Haze Production Rate [$\mathrm{g\ cm^{-2}\ s^{-1}}$] &
$0$, $10^{-15}$, $10^{-14}$, $10^{-13}$, $10^{-12}$, $10^{-11}, 10^{-10}$ \\
Contact Angle [degrees] &
0.3, 5.1, 9.9, 25.8, 45.6, 60.0, 72.5, 84.3, 154.2, 179.7 \\
$K_{zz}$ [$\times$ fiducial] & 0.1$\times$, 1$\times$, 10$\times$ \\\enddata
\end{deluxetable}

\subsection{Aerosol Microphysics Overview}

Our simulations contain photochemical hazes and condensate clouds. Haze production is simulated as a downward flux of spherical particles from the top of the atmosphere. We then consider the processes of coagulation and vertical transport and calculate the particle size distribution. For clouds, we model the microphysics of condensation, evaporation, vertical transport, and nucleation.

Within the framework of classical nucleation theory, nucleation determines how a new condensed phase first forms and can occur through one of two main pathways: homogeneous or heterogeneous nucleation. Homogeneous nucleation occurs when the new phase forms spontaneously within a uniform parent phase, without the aid of any foreign surfaces. Because it requires overcoming a relatively large free-energy barrier associated with creating a new interface, it typically occurs only at very high supersaturations. Heterogeneous nucleation, by contrast, takes place on pre-existing surfaces known as cloud condensation nuclei, or CCN. These surfaces lower the effective interfacial energy and thus the nucleation barrier, enabling appreciable cloud formation to occur at much lower supersaturations. As a result, heterogeneous nucleation is usually the dominant pathway when suitable CCN are abundant. For example, water clouds on Earth typically form on a diverse (and poorly understood) array of CCNs \citep[e.g.][]{andreae_aerosol_cloudinteractions_08,pruppacherMicrophysicsCloudsPrecipitation2010}, while the clouds of Titan are thought to form upon the abundant tholin hazes prevalent in its atmosphere \citep[e.g.][]{xinting_titan_hetnucleation}. Similarly, photochemical hazes produced in the upper atmospheres of sub-Neptunes may serve as the sites for high-altitude cloud formation. 

Whether or not heterogeneous nucleation occurs at significant rates depends sensitively on the \textit{microphysical contact angle} between the cloud-forming and CCN materials. Smaller values for the microphysical contact angle $\theta$ translate to \textit{stronger} cloud-haze interactions by making it easier for clouds to nucleate upon haze CCN. The value of this contact angle for any two substances is difficult to calculate ab-initio and typically requires lab measurements. Confidently predicting this quantity for exoplanet atmospheres is even more difficult due to our limited knowledge of the composition and material properties of exoplanet aerosols. However, \cite{xinting_yu_2021} were able to use surface-energy measurements to constrain the contact angle between KCl and a set of lab-produced hazes \citep{he_particlecolor_sizedist, he_photochemical_haze_formation} to lie somewhere between $0$ and $77$\degree---indicating that substantial cloud-haze interactions are likely present in sub-Neptunian atmospheres. We calculate heterogeneous nucleation rates using the surface-diffusion formulation of \citet{pruppacherMicrophysicsCloudsPrecipitation2010}, adopting a desorption energy of 0.5 eV ($8.0 \times 10^{-13}$ erg) for KCl.\footnote{The desorption energy sets the surface concentration of adsorbed KCl molecules on the haze CCN through the factor $\exp(E_{\rm des}/kT)$. No laboratory value exists for KCl on haze materials, so we retain the generic value in \texttt{CARMA}, which lies between values typical of physisorption ($\sim$0.2 eV) and the $\sim$1.1 eV obtained by scaling to half the latent heat of KCl.} As this quantity is unconstrained for KCl on haze materials, it is largely degenerate with the contact angle in setting the nucleation rate, an uncertainty our broad range of contact angles is intended to span.

% \textcolor{blue}{We calculate heterogeneous nucleation rates using the surface-diffusion formulation of \citet{pruppacherMicrophysicsCloudsPrecipitation2010}, adopting a desorption energy of $2.9 \times × 10^{-13}$ erg ($\approx0.18$ eV). As this quantity is unconstrained for KCl on haze materials, it is largely degenerate with the contact angle in setting the nucleation rate, an uncertainty our broad range of contact angles is intended to span.}

In our framework, heterogeneous nucleation is the sole pathway through which clouds and hazes interact: a haze particle upon which KCl nucleates becomes the core of a 'mixed' cloud particle, and is returned to the haze population should its KCl mantle fully evaporate. Coagulation is computed only within each aerosol population, such that collisional interactions between clouds and hazes — e.g. the scavenging of hazes by cloud particles — are neglected. We expect this omission to have a minor impact on our results, since cloud particles are orders of magnitude less abundant than haze particles in the upper atmosphere where hazes dominate the reflected light, particularly under weak vertical mixing. We provide a brief overview of how cloud-haze interactions impact aerosol distributions in Section \ref{subsection_size_dist} and refer the interested reader to \citet{Nagpal2026} for a more detailed discussion.

\subsection{Spectral Modeling}

We use \texttt{PICASO 4.0} \footnote{https://github.com/natashabatalha/picaso} \citep{batalha_picaso_2019, picas_3.0_mukherjee, mang_picaso4} to calculate reflected-light and transmission spectra. As in \citet{Nagpal2026}, we calculate aerosol opacities from the \texttt{CARMA} particle size distributions by using the Mie scattering code \texttt{pyMieScatt} \citep{pymiescat} to compute the cumulative extinction coefficient $\beta_{e, i}$, single-scattering albedo $\omega_{i}$, and asymmetry parameter $g_{i}$ of the aerosol population in each atmospheric pressure-level $i$. Following the method of \citet{petty_textbook}, we calculate these quantities as follows:

\begin{equation}
    \beta_{e,i} = \int_{0}^{\infty} n_{i}(r)\, Q_{e}(r)\, \pi r^2 \, dr,
\end{equation}
\begin{equation}
    \omega_{i} \equiv \frac{\beta_{s,i}}{\beta_{e,i}} = \frac{\int_{0}^{\infty} n_{i}(r)\, Q_{s}(r)\, \pi r^2 \, dr}{\int_{0}^{\infty} n_{i}(r)\, Q_{e}(r)\, \pi r^2 \, dr},
\end{equation}
\begin{equation}
    g_{i} = \frac{1}{\beta_{s,i}} \int_{0}^{\infty} n_{i}(r)\, Q_{s}(r)\, g(r)\, \pi r^2 \, dr.
\end{equation}Here, $n_i(r)$ denotes the particle number density as a function of particle radius at pressure level $i$, while $\beta_{s,i}$ is the total scattering coefficient. The quantities $Q_s$ and $Q_e$ are the Mie scattering and extinction efficiencies, respectively. All of these optical properties are wavelength-dependent. For the haze particles, we adopt the optical properties of Titan-like tholins from \citet{Khare_tholins}, while for the KCl clouds we use the optical properties of KCl from \citet{palik_kcl, wakeford_sing}, as provided in the \texttt{POSEIDON} aerosol database \citep{poseidon_joss, mullens_2024}. For the mixed cloud particles, we neglect the haze core and treat each particle as a homogeneous KCl sphere.\footnote{We tested this assumption against a core-shell Mie calculation, in which each mixed particle consists of a tholin core surrounded by a KCl mantle with the core mass fraction tracked by \texttt{CARMA}, for a representative 100$\times$ solar metallicity model with a haze production rate of $10^{-11}$ g cm$^{-2}$ s$^{-1}$, $\theta = 25.8^\circ$, and both 0.1$\times$ and 1$\times$ $K_{zz}$. The resulting Bond albedos differ by $<10^{-5}$, as haze particles dominate the aerosol opacity in this regime.} We calculate equilibrium gas-phase abundances using \texttt{FASTCHEM}\footnote{https://github.com/NewStrangeWorlds/FastChem} \citep{fastchem_stock, fastchem2_stock, fastchem_rainout_kitzmann} and combine the resulting gas opacity with the aerosol optical properties described above to generate reflected-light and transmission spectra that include both gas-phase and aerosol contributions.

\subsection{Bond Albedo Calculations} \label{bond_albedo_calculations_subsection}

The Bond albedo ($A_B$) of a planet is formally defined as the fraction of incident stellar power scattered back out to space. It can be written in terms of the spherical albedo $A_s(\lambda)$, the fraction of incident energy reflected at a single wavelength integrated over all angles, as \citep[e.g.][]{Seager2010_textbook, cahoy_2010}
\begin{equation} \label{bond_albedo_equation}
    A_B = \frac{\int A_{s,\lambda}\, I_{\star,\lambda}\,d\lambda}{\int I_{\star,\lambda}\,d\lambda},
\end{equation}
where $I_{\star,\lambda}$ is the stellar intensity at wavelength $\lambda$. Reflected-light models and observations, however, typically provide not $A_s$ but the geometric albedo $A_g$, defined as the ratio of the planet's reflected brightness at full phase to that of an idealized Lambertian disk of the same size. The two are related by the wavelength-dependent phase integral $q$,
\begin{equation}
    A_s = q A_g,
\end{equation}
where
\begin{equation}  \label{eq:q_integral}
    q(\lambda) = \int_{-\pi}^{\pi} \Psi(\alpha,\lambda) \sin|\alpha|\,d\alpha,
\end{equation}
$\alpha$ is the phase angle, and $\Psi(\alpha,\lambda)$ is the reflected-light phase function, normalized such that $\Psi(0,\lambda) = 1$. Combining these expressions gives
\begin{equation} \label{eq:A_B}
    A_B = \frac{\int q_{\lambda} A_{g,\lambda}\, I_{\star,\lambda}\,d\lambda}{\int I_{\star,\lambda}\,d\lambda}.
\end{equation}
In \texttt{PICASO} v4 and earlier, the code returned a quantity specified as the Bond albedo, but which implicitly assumed $q = 1$. Because evaluating $q$ requires reflected-light calculations at many phase angles, it is time intensive and was therefore not computed explicitly in the code base. As part of this work, we have developed new functionality in \texttt{PICASO}, \texttt{inputs.bond\_albedo()}, that computes a phase-integrated Bond albedo by calculating reflected-light spectra at a user-specified series of phase angles spanning 0 to 180$\degree$, which are then used to construct $\Psi$ and evaluate $q$ and $A_B$ (Equations \ref{eq:q_integral} and \ref{eq:A_B}) across a user-specified wavelength range. This functionality has been merged into the \texttt{PICASO} development branch\footnote{\url{https://github.com/natashabatalha/picaso/commit/91cff49aee5df74fcc207727fa476e52dad54f1a}} and will be formally released in \texttt{PICASO} v5 \citep{Batalha_picaso5}.

We adopt a phase resolution of 12$\degree$ throughout and use eight Gauss and Chebyshev angles for the calculations at non-zero phase. Gas-phase scattering is described by a Rayleigh phase function, and aerosol scattering by a two-term Henyey-Greenstein (TTHG) phase function, which requires a forward asymmetry parameter $g_f$, a backward asymmetry parameter $g_b$, and a weighting factor $f$ between the two lobes. As Mie theory provides only a single asymmetry parameter $g_i$ for each layer (Equation~5), we adopt the default prescription of \texttt{PICASO}, following \citet{cahoy_2010}: $g_f = g_i$, $g_b = -g_i/2$, and $f = 1 - g_b^2$, together with delta-Eddington scaling. We compare this approximation to the full Mie phase function of our particle size distributions in Appendix~\ref{app:tthg}. We discuss the physical significance of $q$ in Section~\ref{q_section}, where we show that neglecting it leads to a systematic underestimate of the Bond albedo. We use a single, horizontally uniform atmospheric column at every phase angle, adopting the longitudinally averaged P-T and aerosol profiles described in Section \ref{grid_setup} rather than mapping the full three-dimensional \texttt{CARMA} and GCM output onto the \texttt{PICASO} disk. Our calculation therefore captures the angular dependence of scattering by the aerosol population, but not longitudinal variations in temperature or aerosol distribution across the visible disk.

\section{Microphysical clouds and hazes and effects on albedo spectra} \label{section_size_dist_geometric_albedo}

\subsection{Particle Size Distributions} \label{subsection_size_dist}

The primary outputs of our simulations are particle size distributions for the three aerosol types considered in this paper: hazes, homogeneously nucleated `pure' KCl clouds, and heterogeneously nucleated `mixed' KCl clouds formed on haze particles. Understanding the full particle size distributions is key to predicting aerosol effects on observable atmospheric properties. These size distributions depend sensitively on atmospheric metallicity, haze production rate, and vertical mixing, the main effects of which we summarize below.

\begin{figure*}
    \centering
    \includegraphics[width=0.9\linewidth]{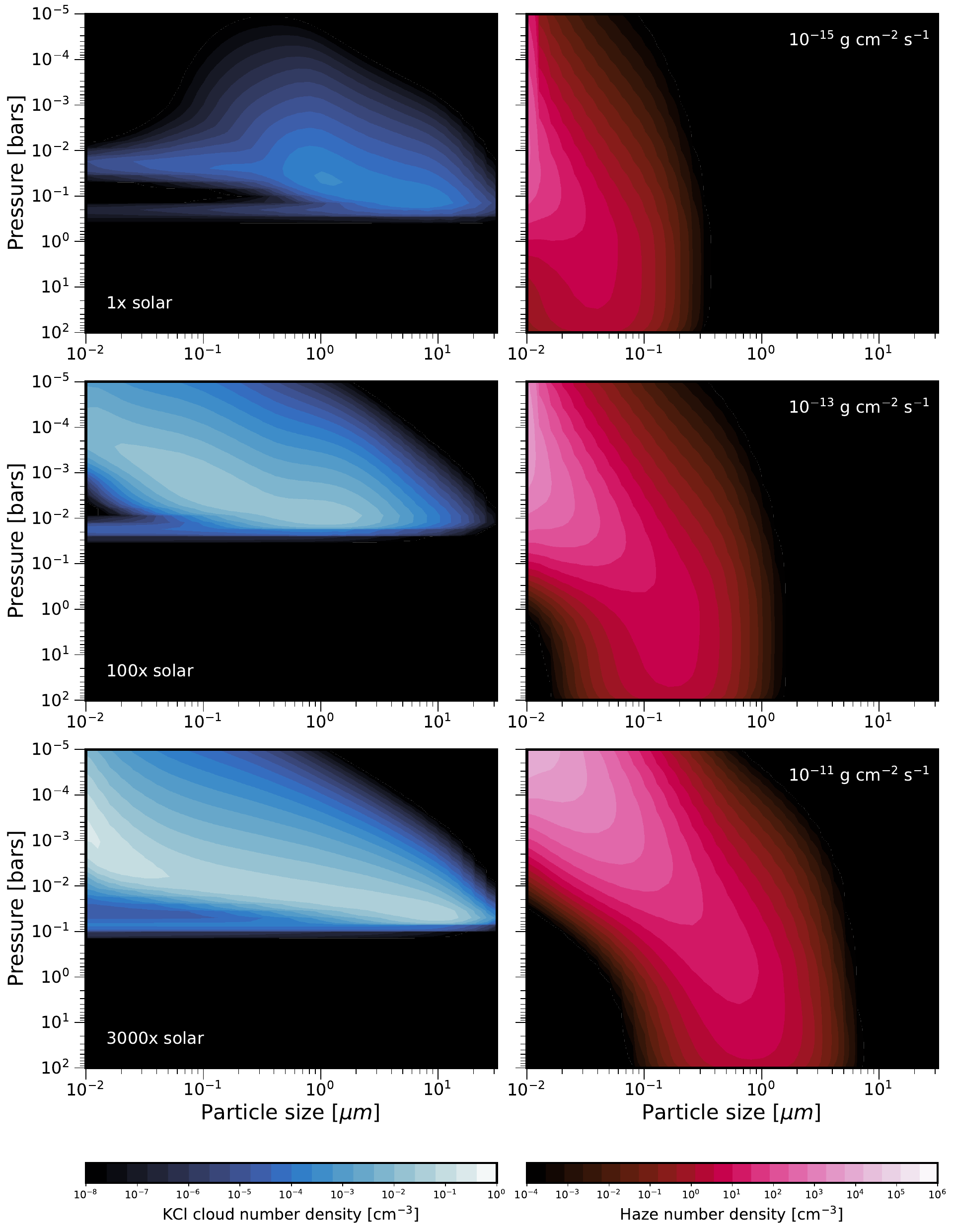}
    \caption{Particle size distributions for pure KCl clouds at three metallicities (left) and hazes at three haze production rates (right). These simulations use our fiducial K$_{zz}$ profiles and assume no cloud-haze interactions. Note the different color-scale for the clouds and hazes. }
    \label{fig:psizes.png}
\end{figure*}

In our \texttt{CARMA} models, increasing metallicity primarily raises the atmospheric mean molecular weight and the mixing ratio below the cloud deck of condensate gas, which we compute using \texttt{FASTCHEM} and which serves as the bottom boundary condition. For species such as KCl, this mixing ratio is a strong function of metallicity, so the abundance of cloud-forming vapor increases accordingly. At a fixed level of vertical mixing, this produces a substantial increase in cloud mass and particle number density at higher metallicities (Figure \ref{fig:psizes.png}, left column). 

The haze production rate controls the number density of particles injected at the top of the atmosphere. At fixed vertical mixing, higher production rates lead to larger particle sizes at a given pressure level through increasingly efficient coagulative growth. Average haze particle size increases with pressure as larger particles sediment to greater depths. These effects are also illustrated in Figure \ref{fig:psizes.png} (right column); we refer the reader to \citet{gao23} for a more detailed discussion of haze microphysics.

\begin{figure*}
    \centering
    \includegraphics[width=1.0\linewidth]{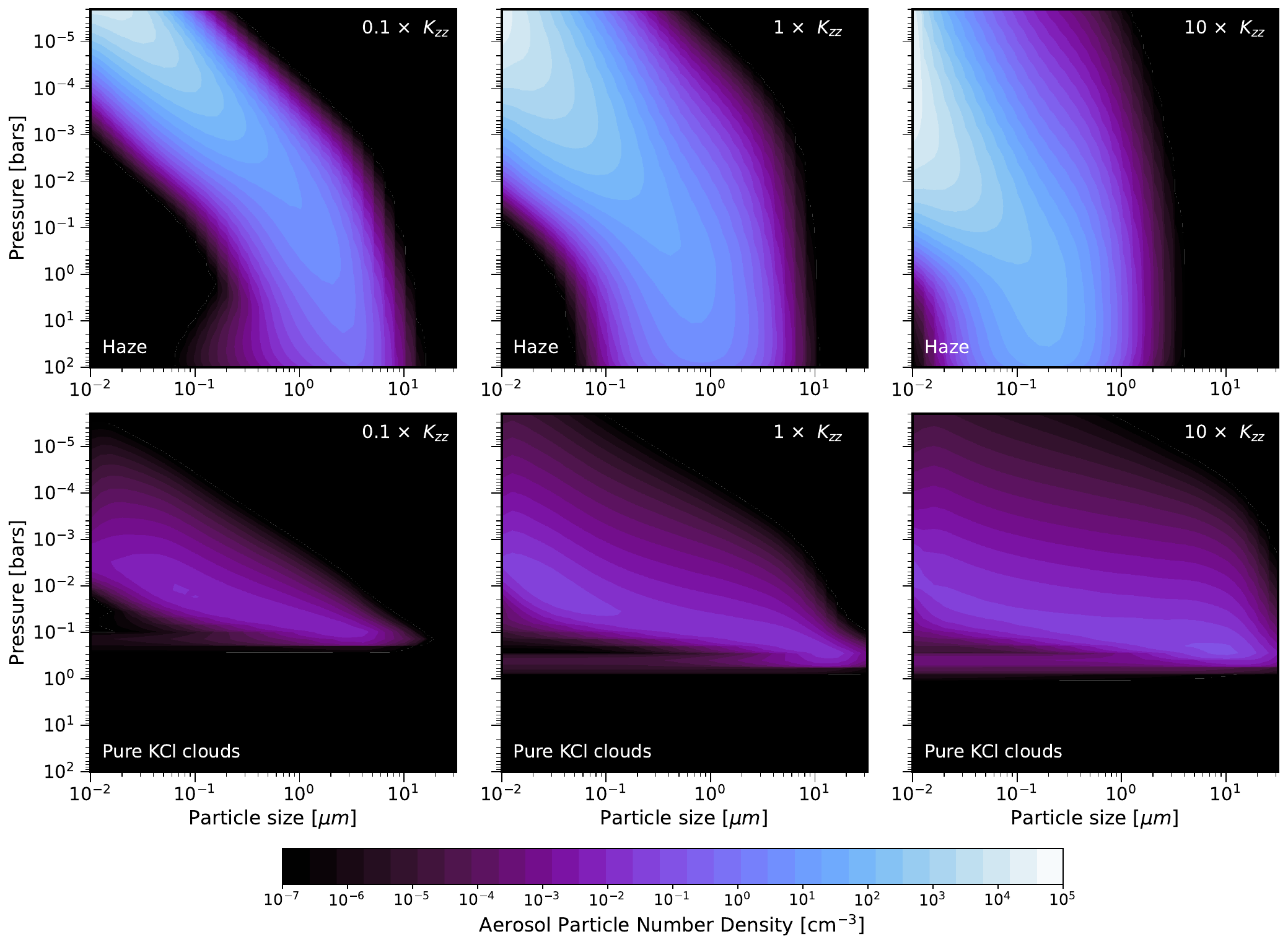}
    \caption{Haze (top) and pure KCl cloud (bottom) particle size distributions for our 0.1, 1, and 10 $\times$ K$_{zz}$ profiles in a  3000 $\times$ solar metallicity atmosphere with a haze production rate of $10^{-11}$ g cm$^{-2}$ s$^{-1}$, assuming no cloud-haze interactions. Weaker vertical mixing enables hazes to efficiently grow through coagulation in the upper atmosphere. Clouds exhibit the opposite trend as stronger vertical mixing promotes cloud formation and growth, increasing the abundance of large high-altitude cloud particles. }
    \label{fig:kzz_psizes.png}
\end{figure*}

Vertical mixing critically modulates aerosol behavior in qualitatively opposite ways for clouds and hazes, as illustrated in Figure \ref{fig:kzz_psizes.png}. Strong vertical mixing promotes cloud formation and growth, increasing both particle number density and average size. Conversely, strong mixing inhibits haze coagulative growth by transporting particles to greater depths before they can grow. As a result, average haze particle size at a given pressure level decreases with increasing $K_{zz}$. 

\begin{figure*}
    \centering
    \includegraphics[width=1.0\linewidth]{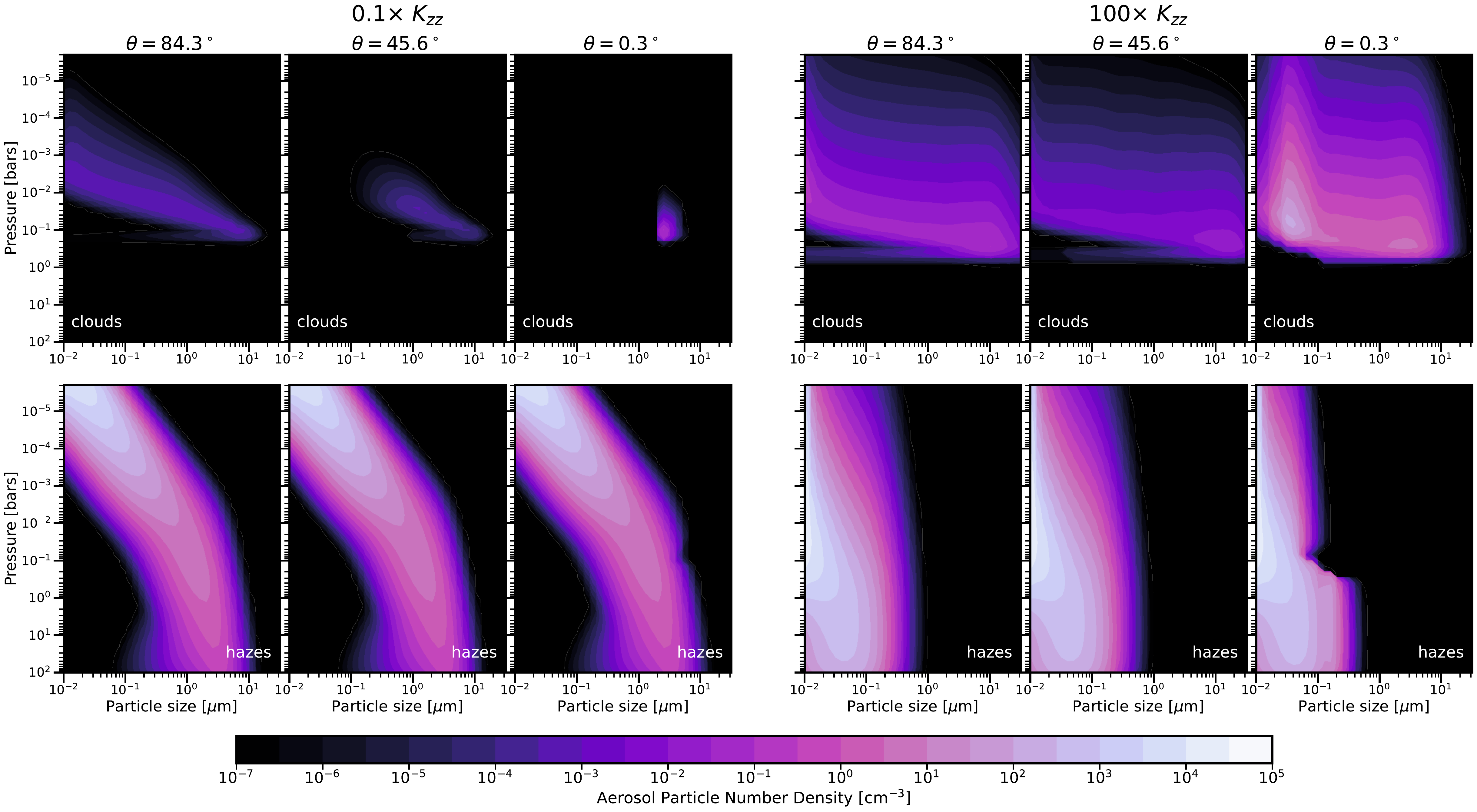}
    \caption{Cloud (top) and haze (bottom) particle size distributions for three microphysical contact angles in a 3000 $\times$ solar metallicity atmosphere with a haze production rate of $10^{-11}$ g cm$^{-2}$ s$^{-1}$ and 0.1$\times$ (left) and 100$\times$ (right) the nominal K$_{zz}$ profile. }
    \label{fig:cloud_haze_interactions_psizes}
\end{figure*}

Cloud-haze interactions via heterogeneous nucleation of KCl on haze CCN can also critically shape these distributions. As shown in our companion paper \citep{Nagpal2026}, this effect becomes significant for contact angles $\lesssim70 \degree$, initially reducing aerosol opacity by facilitating the `wet removal' of aerosols at moderate contact angles ($25\degree \lesssim \theta \lesssim 70\degree $). Smaller contact angles ($\theta \lesssim 25\degree$), however, significantly enhance aerosol opacity by promoting heterogeneous cloud formation at high altitudes. However, the degree to which this behaviour manifests scales strongly with vertical mixing (Figure \ref{fig:cloud_haze_interactions_psizes}). While cloud-haze interactions under strong mixing (100$\times$ $K_{zz}$) dramatically reshape aerosol particle size distributions through facilitating wet removal and cloud enhancement, they have relatively minor effects under weak mixing (0.1$\times$ $K_{zz}$) due to the suppression of cloud formation and growth as a whole. 

\subsection{Trends in Geometric Albedo}

\begin{figure*}
    \centering
    \includegraphics[width=1.0\linewidth]{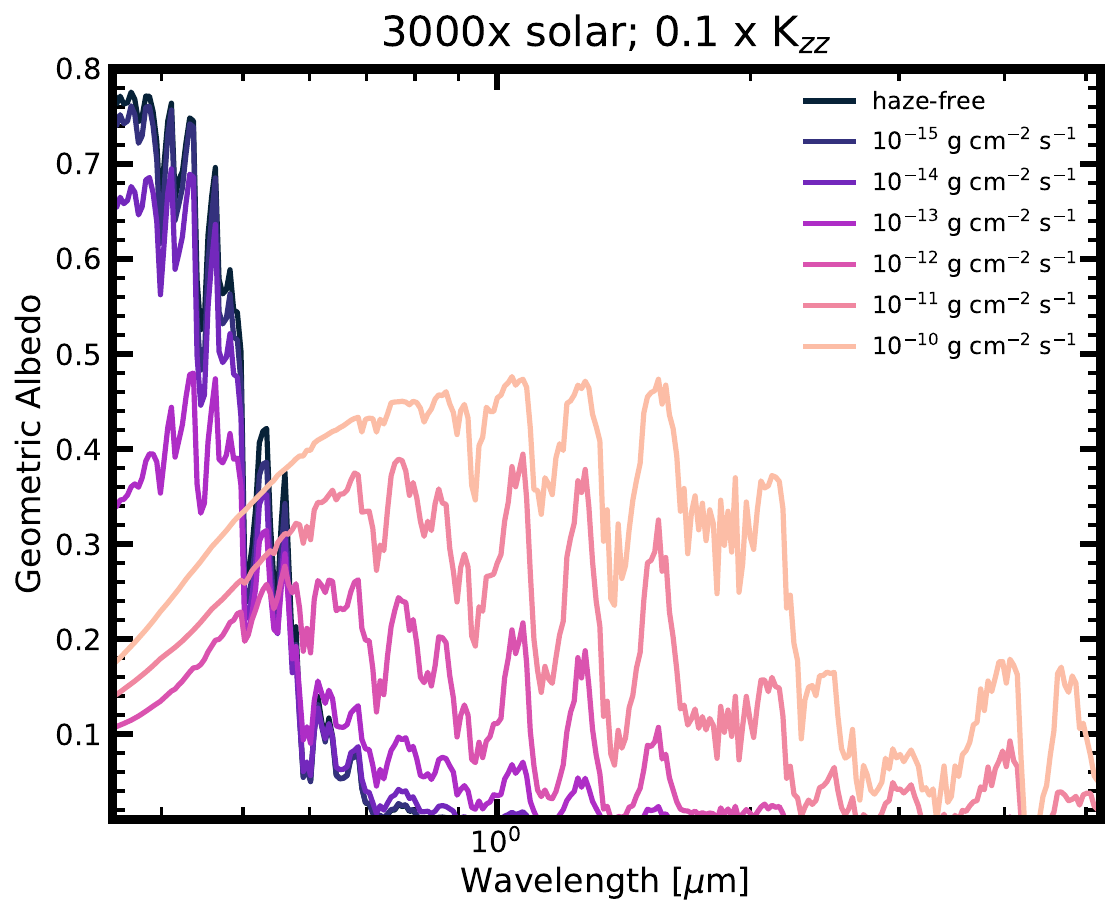}
    \caption{Geometric albedo spectra for a range of haze production rates ($10^{-15}$ to $10^{-10}$ g cm$^{-2}$ s$^{-1}$, in addition to a clear case) in a 3000$\times$ solar metallicity simulation with 0.1 $\times$ K$_{zz}$. The rise to larger particle sizes with increasing haze production rate facilitates a transition to Mie scattering that raises the geometric albedo across the near-to-mid infrared while decreasing it in the optical.}
    \label{fig:3000xsolar_0.1xkzz_geometric_albedo_spectra}
\end{figure*}

We begin by examining how microphysical clouds and hazes affect geometric albedo spectra in the case where cloud-haze interactions are negligible ($\theta\sim180 \degree$). All simulations contain KCl clouds, but under homogeneous nucleation these form too deep in the atmosphere to contribute appreciably to the reflected light spectra. For haze production rates below $10^{-13}$ g cm$^{-2}$ s$^{-1}$, the geometric albedo rises sharply at wavelengths shorter than $0.4 \, \mu$m and is near-zero at longer wavelengths (Figure \ref{fig:3000xsolar_0.1xkzz_geometric_albedo_spectra}) due to Rayleigh scattering from gas in the atmosphere. As the haze production rate increases and average particle number densities and sizes grow, the spectrum transitions to a Mie scattering regime. The larger haze particles are more reflective, raising the geometric albedo to $\sim 0.3 -0.4$ in the near-infrared ($\sim 1$--$2\mu$m) while it decreases in the optical due to the higher imaginary refractive index of tholin hazes at short wavelengths. This near-infrared brightening implies an elevated Bond albedo, since GJ 1214's stellar emission peaks near $1\mu$m, as we will soon discuss in Section \ref{bond_albedo_section}.

\begin{figure*}
    \centering
    \includegraphics[width=1.0\linewidth]{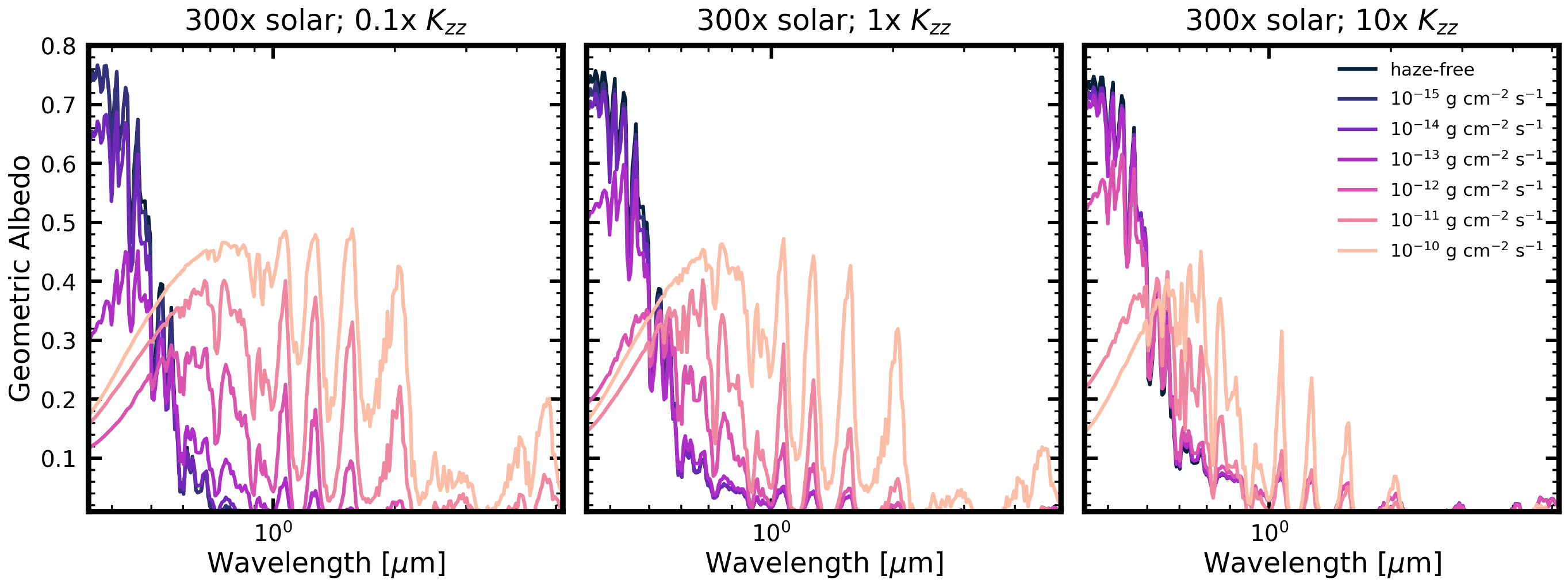}
    \caption{Similar to Figure \ref{fig:3000xsolar_0.1xkzz_geometric_albedo_spectra} but for simulations with 300$\times$ solar metallicity and three different K$_{zz}$ profiles. }
    \label{fig:100xsolar_all_kzz_geometric_albedo_spectra}
\end{figure*}

This elevation of geometric albedo at high haze production rates is relatively insensitive to atmospheric metallicity, as 300$\times$ solar metallicity simulations show similar trends (Figure \ref{fig:100xsolar_all_kzz_geometric_albedo_spectra}). Minor differences to the 3000$\times$ solar metallicity case arise because of the different gas composition and rates of coagulative growth arising from changes in the atmospheric dynamic viscosity, which increases with metallicity.

In contrast, vertical mixing strength has a more pronounced impact on geometric albedos. Figure \ref{fig:100xsolar_all_kzz_geometric_albedo_spectra} illustrates that increasing K$_{zz}$ leads to significant reductions in near-infrared geometric albedos at high haze production rates. This is primarily caused by the shift to smaller haze particle sizes under stronger vertical mixing, as discussed earlier. Although KCl cloud abundance increases with stronger vertical mixing, the bulk of the cloud distribution remains too deep to significantly affect the geometric albedo.

\subsection{The Impact of Cloud-Haze Interactions on Sub-Neptune Geometric Albedos} \label{sec:cloud_haze_interactions}

\begin{figure*}
    \centering
    \includegraphics[width=1.0\linewidth]{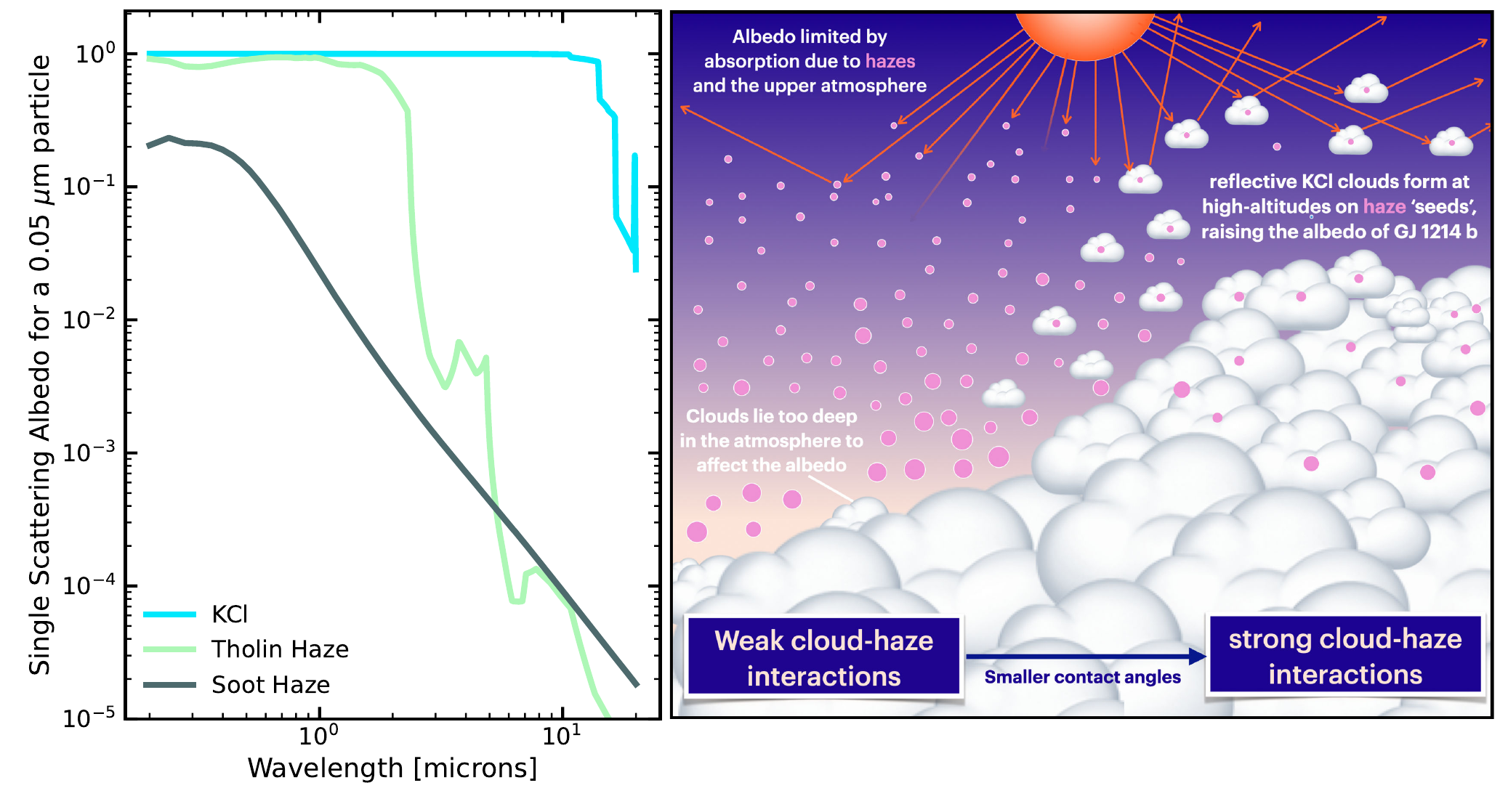}
    \caption{\textbf{Left}: Single-scattering albedo for $r =0.05 \mu$m particles made of KCl, tholin haze, and soot haze. The near-ideal reflectivity of KCl clouds across a wider wavelength range compared to these hypothesized haze compositions is clearly visible. \textbf{Right}: A pathway through which cloud-haze interactions may help elevate the Bond albedo of GJ 1214 b. In this scenario, the presence of an abundant population of photochemical haze particles enables KCl cloud formation at high-altitudes via the heterogeneous nucleation of KCl on haze cloud condensation nuclei (CCN) or `seeds'. Owing to the exceptionally reflective nature of KCl, this may increase the planet's albedo overall. }
    \label{fig:ssa_plot}
\end{figure*}

We now examine how cloud-haze interactions — parametrized by the microphysical contact angle $\theta$ as described in Section \ref{sec:modelling} — affect the geometric albedo spectra of warm sub-Neptunes. As established in Section \ref{subsection_size_dist}, moderate contact angles reduce aerosol opacity via haze wet-removal, while small contact angles ($\theta \lesssim 25^{\circ}$) promote the formation of abundant high-altitude KCl clouds. Given KCl's near-unity single-scattering albedo across a broad wavelength range (Figure \ref{fig:ssa_plot}), this cloud-enhancement regime produces a pronounced increase in geometric albedo. 

\begin{figure*}
    \centering
    \includegraphics[width=1.0\linewidth]{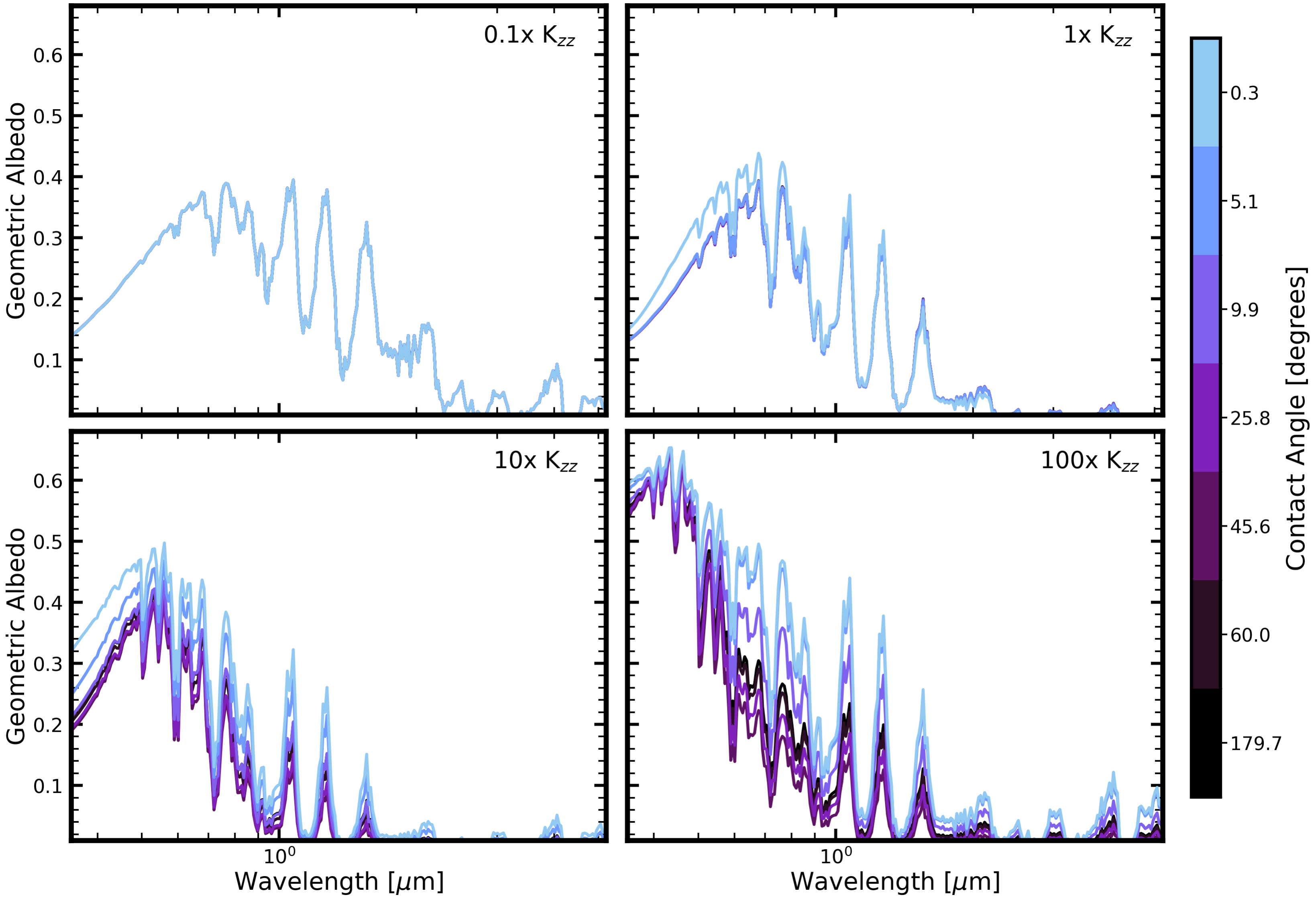}
    \caption{Geometric albedo spectra as a function of the microphysical contact angle and vertical mixing strength for a 3000 $\times$ solar metallicity atmosphere with a haze production rate 10$^{-11}$ g cm$^{-2}$ s$^{-1}$. Strong cloud-haze interactions (corresponding to small contact angles) elevate the geometric albedo at all wavelengths due to the formation of abundant high-altitude KCl clouds nucleated on haze particles.  }
    \label{fig:cloud_haze_interactions_geometric_albedo_spectra}
\end{figure*}

Figure \ref{fig:cloud_haze_interactions_geometric_albedo_spectra} shows geometric albedo spectra as a function of contact angle for a $3000\times$ solar metallicity atmosphere with a haze production rate of $10^{-11}$ g cm$^{-2}$ s$^{-1}$ across four orders of magnitude in vertical mixing ($0.1\times$ to $100\times$ $K_{zz}$). The impact of cloud-haze interactions on geometric albedo increases strongly with mixing strength: the $0.1\times$ $K_{zz}$ case shows no variation with contact angle, while the $10\times$ and $100\times$ $K_{zz}$ simulations exhibit substantial changes, consistent with the particle size distribution trends discussed in Section \ref{subsection_size_dist}.

This behavior can be understood as follows. As discussed in Section \ref{subsection_size_dist}, weak vertical mixing sharply suppresses cloud formation, minimizing the significance of heterogeneous nucleation driven cloud-haze interactions. This then propagates to the lack of variation in geometric albedo spectra for low $K_{zz}$. Conversely, cloud-haze interactions substantially reshape particle size distributions at high $K_{zz}$. In this regime, cloud-haze interactions first reduce geometric albedo at $\theta \lesssim 45.6^{\circ}$ --- reflecting the wet-removal regime --- before producing a significant increase at $\theta \lesssim 25^{\circ}$ upon entering the cloud-enhancement regime. This increase is especially prominent in the visible, where the geometric albedo nearly doubles from $\sim$0.25 to $\sim$0.5 for the $100\times$ $K_{zz}$ simulations, and extends into the near-infrared ($1$--$4\,\mu$m), where high-altitude clouds produce significant albedos in-between molecular absorption bands.

\section{Calculating the Bond Albedo of GJ 1214 b} \label{bond_albedo_section}

Having established how aerosol microphysics shapes geometric albedo spectra, we
now turn to what those spectra imply for GJ~1214~b's Bond albedo, and in
particular whether reproducing its measured value demands the `maximally
reflective' haze invoked by \citet{kempton_miri}. 

Section~\ref{section_size_dist_geometric_albedo} identified two distinct routes to a reflective warm sub-Neptune. In the absence of cloud-haze interactions, the geometric albedo is controlled primarily by haze particle size: weak vertical mixing and high haze production rates drive coagulative growth to large radii, moving the spectrum from a Rayleigh-dominated regime bright only below $0.4\,\mu$m into a Mie regime with $A_g \sim 0.3$--$0.4$ across 1--2$\,\mu$m, with metallicity playing a comparatively minor role. Under strong mixing, cloud-haze interactions open a second route, in which small contact angles nucleate abundant high-altitude KCl clouds and nearly double the visible geometric albedo. 

Neither result translates immediately into a Bond albedo, however, since $A_g$ describes light reflected back toward the observer at full phase at a single wavelength, whereas $A_B$ is the fraction of all incident stellar power returned to space. Connecting the two requires weighting by the stellar spectrum --- which for an M4.5 dwarf like GJ~1214 places most of the weight near $1\,\mu$m --- and integrating over all viewing geometries. The effect of the latter is captured by the phase integral $q$, which requires reflected-light calculations across many orbital phases and is therefore often neglected or approximated, but which, as we show below, can approach a factor of two in aerosol-rich atmospheres.

\subsection{The importance of the phase integral  $q$} \label{q_section}

As described in Section~\ref{bond_albedo_calculations_subsection}, converting a geometric albedo spectrum into a Bond albedo requires the phase integral $q$ (Equation 9). The phase integral is difficult to determine, as it depends sensitively on the shape of the reflected-light phase function $\Psi(\alpha, \lambda)$, and though $q$ and $\Psi$ are rarely measurable for exoplanets --- and still somewhat difficult for Solar System planets --- estimating $A_B$ from reflected-light models requires knowledge of both.

\begin{figure*}
    \centering
    \includegraphics[width=1.0\linewidth]{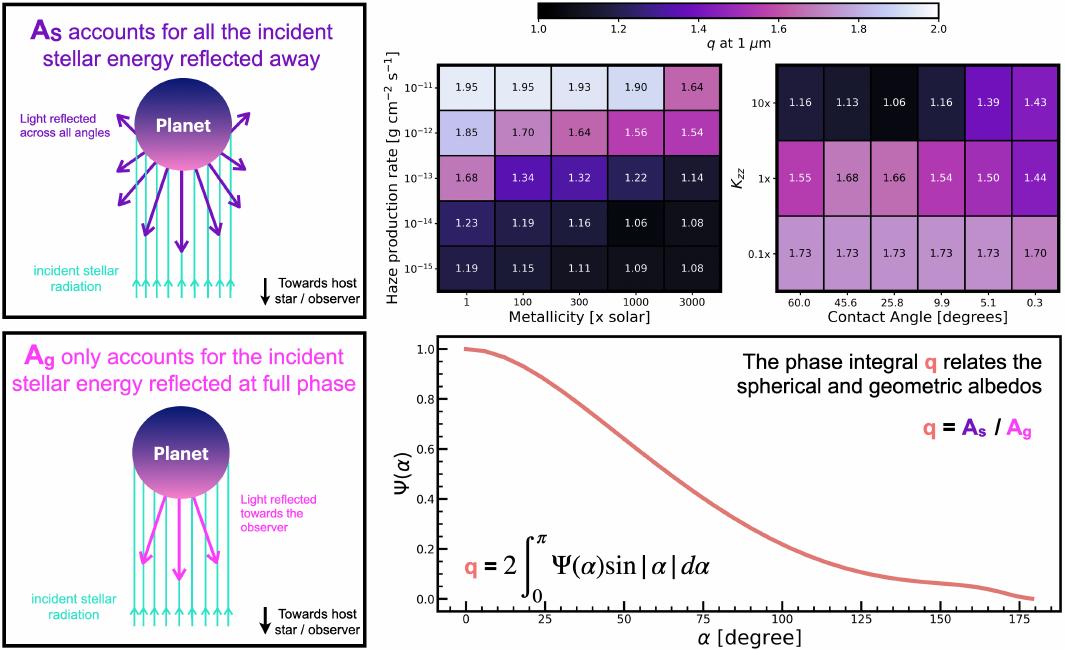}
    \caption{\textbf{Left:} Illustration of the difference between a planet's geometric ($A_g$) and spherical ($A_s$) albedos at a given wavelength. \textbf{Bottom-right}: The phase integral $q = A_s/A_g$. \textbf{Top-right}: $q$ at 1 $\mu$m as a function of metallicity and haze production rate  (assuming no cloud haze interactions and fiducial K$_{zz}$; left sub-panel) for a subset of our grid. The right sub-panel shows the same but as a function of contact angle and K$_{zz}$ for simulations with 3000 $\times$ solar metallicity and $10^{-12}$ g cm$^{-2}$ s$^{-1}$ haze production rate. We note that $q$ is always $>1$ and can approach $\sim2$ for certain models in our grid. }
    \label{q_illustrating_figure}
\end{figure*}

Crucially, \textit{$q$ is typically not one}: characteristic values of $q\sim1.3$--1.4 are found for Solar System giants at optical wavelengths \citep[e.g.][]{tomasko_jupiter_pioneer_78,tomasko_saturn_pioneer_84,cahoy_2010,dyudina_jupiter_saturn_2016}, with $q\sim1.7$--3 possible for hot Jupiters \citep[e.g.][]{heng_albedo_problem,heng_closed_form}. Across most of our grid, $q>1.3$ at $\sim$1\ $\mu$m --- near the peak of GJ~1214's stellar emission --- approaching $q\sim2$ for models with high haze production rates at lower metallicities (Figure~\ref{q_illustrating_figure}). These values are consistent with those of the three-dimensional GCMs of \citet{maria_sn_hazes}, which compute the Bond albedo from the full reflected-light phase curve and imply effective phase integrals of $\sim$1.5--1.6 for their simulations with haze production rates of $10^{-11}$--$10^{-10}$ g cm$^{-2}$ s$^{-1}$ (Appendix~\ref{app:gcm_albedo}). Neglecting the phase integral, which is equivalent to assuming $q=1$, therefore leads to an underestimate of $A_B$. We now apply the $q$-aware calculation described in Section~\ref{bond_albedo_calculations_subsection} to explore pathways towards explaining GJ~1214~b's elevated Bond albedo.

\subsection{Elevating the Bond Albedo of GJ 1214 b}

\begin{figure*}
    \centering
    \includegraphics[width=1.0\linewidth]{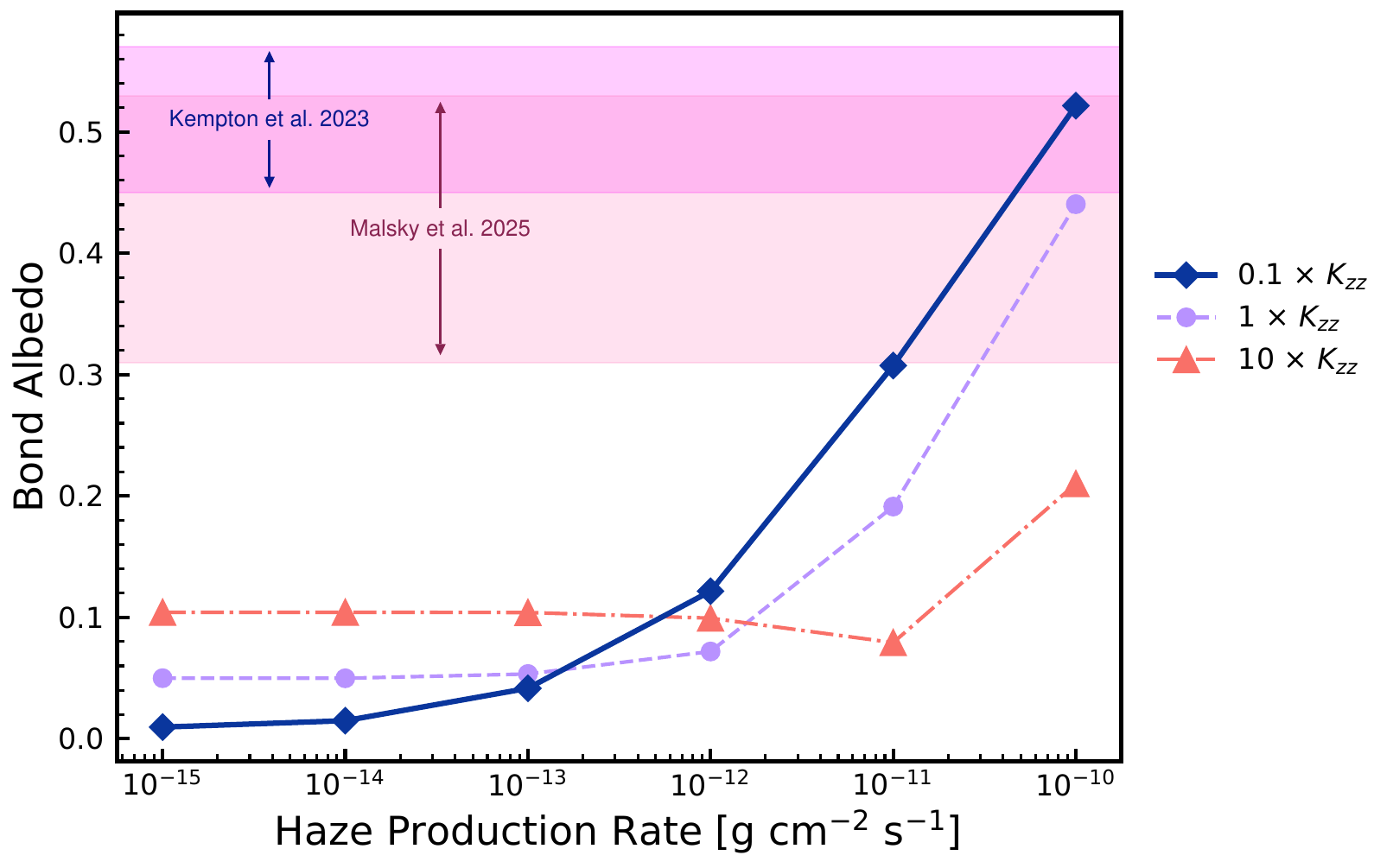}
    \caption{Bond albedo as a function of haze production rate for models with 3000 $\times$ solar metallicity and negligible cloud-haze interactions. The constraints reported by \citet{kempton_miri} and \citet{Malsky_2025} for GJ 1214 b are highlighted in fuchsia and pink respectively whereas solid diamonds, dashed lavender, and dash-dotted salmon line-styles show cases with 0.1, 1, and 10 $\times$ K$_{zz}$ profiles respectively. Models with weak vertical mixing and haze production rates of $10^{-11}$ and $10^{-10}$ g cm$^{-2}$ s$^{-1}$ can elevate GJ 1214 b's Bond albedo to its observed levels, even whilst assuming tholin haze optical properties \citep{Khare_tholins}. }
    \label{fig:bond_albedo_vs_haze}
\end{figure*}

We calculate reflected light spectra across phases from 0 to 179$\degree$, $q$, and $A_B$ from our entire grid of \texttt{CARMA} models. Figure \ref{fig:bond_albedo_vs_haze} shows the Bond albedo as a function of haze production rate and $K_{zz}$ for our 3000$\times$ solar metallicity simulations. We find that haze production rates of $10^{-11}$-- $\sim10^{-10}$ g cm$^{-2}$ s$^{-1}$ can elevate GJ 1214 b's Bond albedo to that observed \citep{kempton_miri, Malsky_2025}. Weaker vertical mixing (0.1 $\times$ K$_{zz}$ profiles) yields higher values for the Bond albedo via the previously discussed transition to larger haze particle sizes and resulting enhanced near-infrared geometric albedos. Crucially, such elevated Bond albedos are achievable even assuming `standard' Titan-like tholin optical properties \citep{Khare_tholins},  without invoking a `maximally-reflective' haze as suggested by \citet{kempton_miri}. 

As discussed previously, weak vertical mixing increases the efficiency of haze coagulative growth \citep[e.g.][]{lavvas_koskinen, ohno_kawashima_super_rayleigh}, producing larger average particle sizes at a given pressure level. The higher single scattering albedos of these particles across a wide wavelength range (see Appendix \ref{app:grid}) drive a pronounced rise in the near-infrared geometric albedo spectrum. Since GJ 1214's stellar emission peaks near 0.96$\mu$m, this near-infrared brightening translates directly into an elevated Bond albedo via Equation \ref{bond_albedo_equation}. Phase integral values of $q\gtrsim1.5$ (Figure \ref{q_illustrating_figure}) also contribute to raising $A_B$, while cloud-haze interactions have a negligible effect under weak vertical mixing. 

At low haze production rates, simulations with strong vertical mixing exhibit significantly higher Bond albedos than those with weaker mixing (Figure \ref{fig:bond_albedo_vs_haze}). The primary driver is enhanced KCl cloud formation under stronger mixing \citep[e.g.][]{gao_benneke}. However, as these clouds do not form in sufficient abundances via homogeneous nucleation at the high altitudes most effective at reflecting stellar irradiation, the Bond albedo only reaches $\sim$ 0.1 for haze production rates $\leq 10^{-11}$ g cm$^{-2}$ s$^{-1}$. In this regime, $A_B$  is driven by KCl clouds, but at $10^{-10}$ g cm$^{-2}$ s$^{-1}$, it rises to $\sim 0.2$, driven instead by increased haze abundance.

\begin{figure*}
    \centering
    \includegraphics[width=1.0\linewidth]{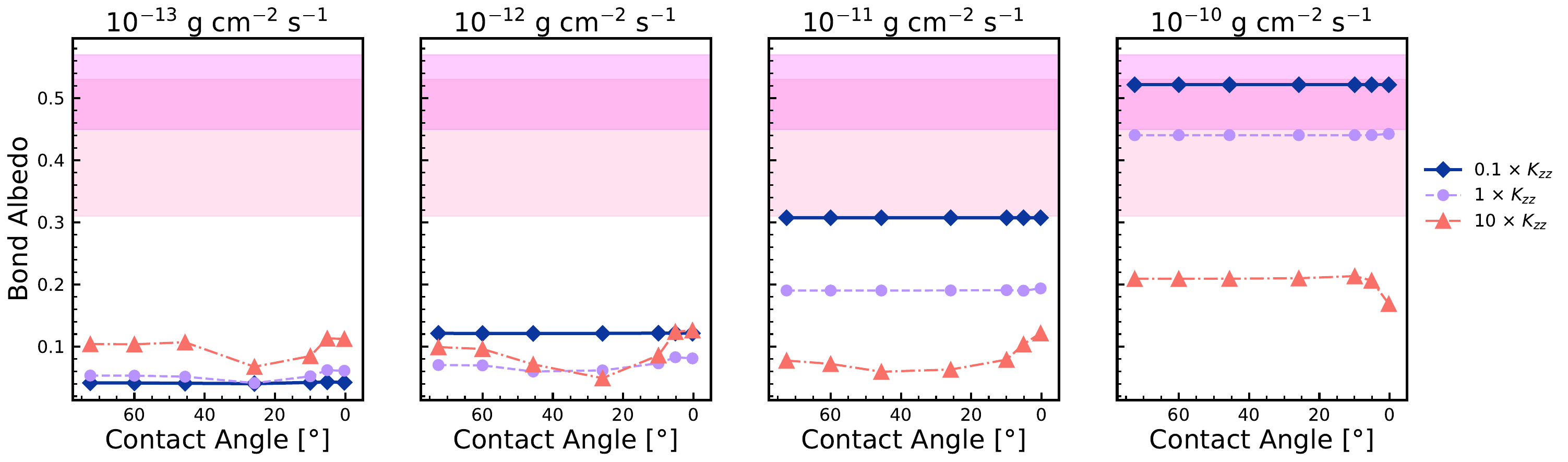}
    \caption{Bond albedo as a function of the microphysical contact angle for simulations with 3000$\times$ solar metallicity. From left to right, different panels show haze production rates from $10^{-13}$ to $10^{-10}$ g cm$^{-2}$ s$^{-1}$. As in Figure \ref{fig:bond_albedo_vs_haze}, solid diamonds, dashed lavender, and dash-dotted salmon line-styles show cases with 0.1, 1, and 10 $\times$ K$_{zz}$ profiles respectively, whereas the regions highlighted in fuchsia and pink show the values inferred by \citet{kempton_miri} and \citet{Malsky_2025} for GJ 1214 b's Bond albedo. Cloud-haze interactions exert a sub-dominant effect on the Bond albedo of GJ 1214 b.}
    \label{fig:bond_albedo_contact_angle}
\end{figure*}

The `wet-removal' and `cloud-enhancement' regimes arising from cloud-haze interactions also affect $A_B$ under strong vertical mixing (Figure \ref{fig:bond_albedo_contact_angle}). Moderate contact angles ($60\degree \gtrsim \theta \gtrsim 20 \degree$) typically reduce $A_B$ via causing an overall reduction in aerosol number density, while smaller contact angles (corresponding to strong cloud-haze interactions) can increase $A_B$, albeit only to $\sim 0.2$, insufficient to explain the observations. However, we find that the impact of cloud-haze interactions is sub-dominant to the changes driven by varying the haze production rate or $K_{zz}$. This is illustrated by the $0.1 \times$ $K_{zz}$ simulations in Figure \ref{fig:bond_albedo_contact_angle}, which show no discernible variation in $A_B$ with contact angle. One reason why the relatively large changes in geometric albedo caused by cloud-haze interactions (i.e. Figure \ref{fig:cloud_haze_interactions_geometric_albedo_spectra}) do not propagate to $A_B$ is that they occur primarily in the optical and near-UV, rather than near $\sim 1 \mu$m where GJ 1214 b's stellar emission peaks. We will briefly discuss the effect of varying stellar type on the albedo in Section \ref{stellar_type_dependence}.

In all, we find that atmospheres with moderately weak vertical mixing (our 0.1 $\times$ $K_{zz}$ profiles) and haze production rates $\sim 10^{-11}$--$10^{-10}$ g cm$^{-2}$ s$^{-1}$ can explain GJ 1214 b's observed Bond albedo under our modeling framework, assuming tholin-like hazes. As shown in Appendix \ref{app:grid}, this holds at every metallicity we consider: the maximal Bond albedo attained across contact angles is relatively insensitive to atmospheric metallicity\footnote{We caution that this decoupling holds only to the extent that metallicity does not itself strongly influence the haze production rate, which our models take as a free parameter rather than deriving from photochemistry.}, and is instead set by the haze production rate and the strength of vertical mixing. 

\section{Discussion} \label{sec:discussion}

\subsection{The Transmission Spectrum of GJ 1214 b}
\label{sec:transmission_spectrum}

Since the pioneering measurements of \citet{kreidberg_clouds} that established the unambiguous presence of aerosols, GJ 1214 b's notoriously flat transmission spectrum has challenged and spurred the development of exoplanet atmosphere and aerosol models. More recent JWST/MIRI and NIRSpec observations have further revealed the likely presence of an extremely metal-rich atmosphere. Here, we briefly investigate whether our microphysical cloud and haze models can simultaneously explain GJ 1214 b's transmission spectrum and Bond albedo.

\begin{figure*}
    \centering
    \includegraphics[width=\linewidth]{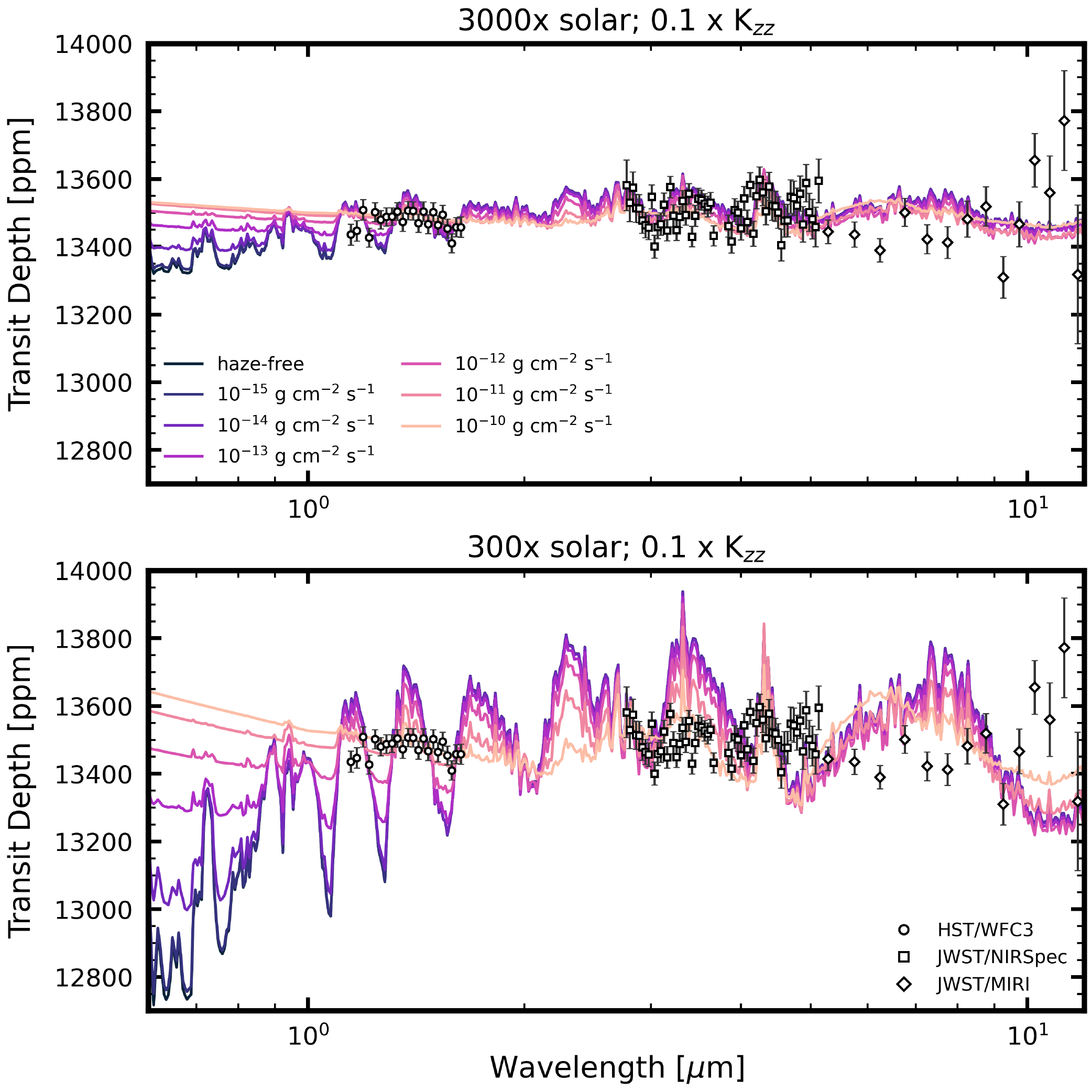}
    \caption{Transmission spectra vs. haze production rate for simulations with 0.1$\times$ K$_{zz}$, and haze production rates from $10^{-15}$ to $10^{-10}$ g cm$^{-2}$ s$^{-1}$ in addition to a haze-free case. The top and bottom panel show cases with 3000 and 300$\times$ solar metallicity respectively. Overplotted is a composite dataset consisting of the transmission spectrum as measured by HST/WFC3 \citep{kreidberg_clouds}, JWST/NIRSpec \citep{schlawin_24_gj1214b}, and JWST/MIRI \citep{kempton_miri}.  }
    \label{fig:twopanel_transmission.png}
\end{figure*}

We begin with the 3000$\times$ solar metallicity, 0.1$\times$ $K_{zz}$, high haze production rate models found to be compatible with GJ 1214 b's Bond albedo regardless of contact angle (Section \ref{bond_albedo_section}). Figure \ref{fig:twopanel_transmission.png} shows the transmission spectra of these models for haze production rates between $10^{-15}$ and $10^{-10}$ g cm$^{-2}$ s$^{-1}$, in addition to a haze-free case. All models are qualitatively consistent with JWST observations, though haze production rates $\geq 10^{-12}$ g cm$^{-2}$ s$^{-1}$ are required to match the HST/WFC3 data. These same haze production rates also lead to elevated Bond albedos consistent with those of GJ 1214 b.

However, these are not the only models that fit the transmission spectrum. More broadly, many 3000$\times$ solar metallicity models fit the transmission spectrum comparably well. This includes 10$\times$ $K_{zz}$ simulations across a wide range of haze production rates, where clouds dominate the aerosol opacity — though these models are insufficiently reflective to explain the measured Bond albedo. Conversely, lower metallicity models (like 300$\times$ solar) with weak mixing and large haze production rates can reach high geometric and Bond albedos, but generally predict infrared transmission features larger than observations allow (Figure \ref{fig:twopanel_transmission.png}). Thus, \textit{high-metallicity atmospheres with weak vertical mixing and haze production rates $\sim 10^{-11}$ - $10^{-10}\ \text{g cm}^{-2}\ \text{s}^{-1}$ can simultaneously explain GJ 1214 b's albedo and transmission spectrum}. 

\subsection{Haze Type} \label{sec:haze_type}

Our microphysical modeling adopts tholin-like optical properties \citep{Khare_tholins} for GJ 1214 b's hazes, to remain as self-consistent as possible with respect to the GCM-derived temperature-pressure profiles of \citet{maria_sn_hazes}. Under this assumption, our predicted haze particle size distributions yield a Bond albedo consistent with the observed value of $\sim$0.45 for haze production rates $\sim10^{-11}$--$10^{-10}$ g cm$^{-2}$ s$^{-1}$. \citet{kempton_miri} argued that tholin-like compositions were insufficiently reflective to match GJ 1214 b's observed albedo and phase curve shape, motivating them to consider a hypothetical ``maximally reflective'' haze. Their tholin models, however, did not vary the vertical mixing strength or extend to haze production rates of $10^{-10}$ g cm$^{-2}$ s$^{-1}$ — precisely the conditions under which we find coagulation produces large, reflective particles. Our results indicate that the hypothesized extremely reflective material properties are not required, provided that haze particles are relatively large and that the phase integral is properly accounted for when converting geometric albedo to Bond albedo.

\begin{figure*}
    \centering
    \includegraphics[width=\linewidth]{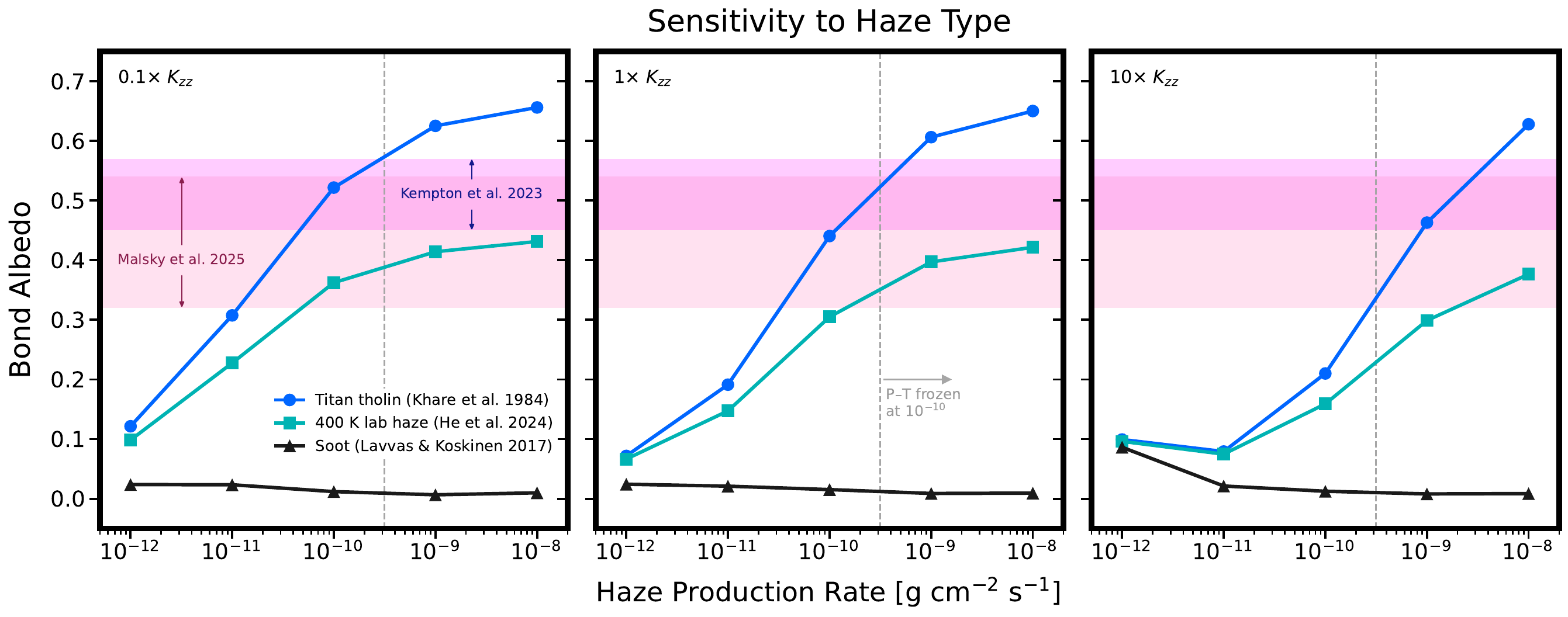}
    \caption{Bond albedo as a function of haze production rate for three haze compositions: Titan tholin (\citet{Khare_tholins}; blue circles), a 400 K water-rich laboratory haze analog (\citet{he_23_hazes}; teal squares), and soot (\citet{lavvas_koskinen}; black triangles). All models assume 3000$\times$ solar metallicity and a KCl-haze contact angle of 179.7$^\circ$; panels show 0.1$\times$, 1$\times$, and 10$\times$ the fiducial $K_{zz}$. For each production rate and mixing strength, all three compositions use identical CARMA particle size distributions, such that only the haze optical constants differ. Models to the right of the dashed line ($>10^{-10}$ g cm$^{-2}$ s$^{-1}$) adopt the temperature-pressure profile of the $10^{-10}$ g cm$^{-2}$ s$^{-1}$ GCM (Section~\ref{sec:haze_production}).}
    \label{haze_type_figure}
\end{figure*}

Many other haze compositions have been proposed for sub-Neptune atmospheres, including laboratory-generated photochemical hazes \citep[e.g.][]{horst_experiments, he_particlecolor_sizedist, he_photochemical_haze_formation, corrales_haze_co_2023}, diamond hazes \citep{ohno_diamond}, and sulfur-based hazes \citep[e.g.][]{zahnle_51erib_haze_16,gao_sulfur_haze, chao_he_sulfur, jordan_organosulfur_26}. To assess the sensitivity of our results to haze composition, we recompute the Bond albedos of our 3000$\times$ solar models using the optical constants of two alternative materials — a laboratory haze analog produced in a water-rich gas mixture at 400 K \citep{he_23_hazes} and soot \citep{lavvas_koskinen} — while holding the haze particle size distributions fixed (Figure~\ref{haze_type_figure}). Soot-like hazes are strongly absorbing, yielding $A_B \lesssim 0.03$ for all mixing strengths and haze production rates $\geq10^{-11}$ g cm$^{-2}$ s$^{-1}$ — comparable to or below our haze-free models — and can therefore be ruled out as the dominant aerosol in GJ 1214 b's upper atmosphere. The \citet{he_23_hazes} haze is $\sim$20 times more absorbing than Titan tholin at $\sim$1 $\mu$m, lowering $A_B$ by $\sim$30\% relative to our tholin models. It reaches the range inferred by \citet{Malsky_2025} only for haze production rates $\gtrsim10^{-10}$ g cm$^{-2}$ s$^{-1}$ and weak to moderate mixing, and its Bond albedo saturates at $\sim$0.43 even at $10^{-8}$ g cm$^{-2}$ s$^{-1}$, below the range of \citet{kempton_miri}. Thus, while GJ 1214 b's high Bond albedo does not require exotic, maximally reflective hazes, it does favor hazes that scatter efficiently near 1 $\mu$m, where GJ 1214's stellar emission peaks. 

\subsection{Haze Charging} \label{sec:haze_charging}

\begin{figure}
    \centering
    \includegraphics[width=0.5\textwidth]{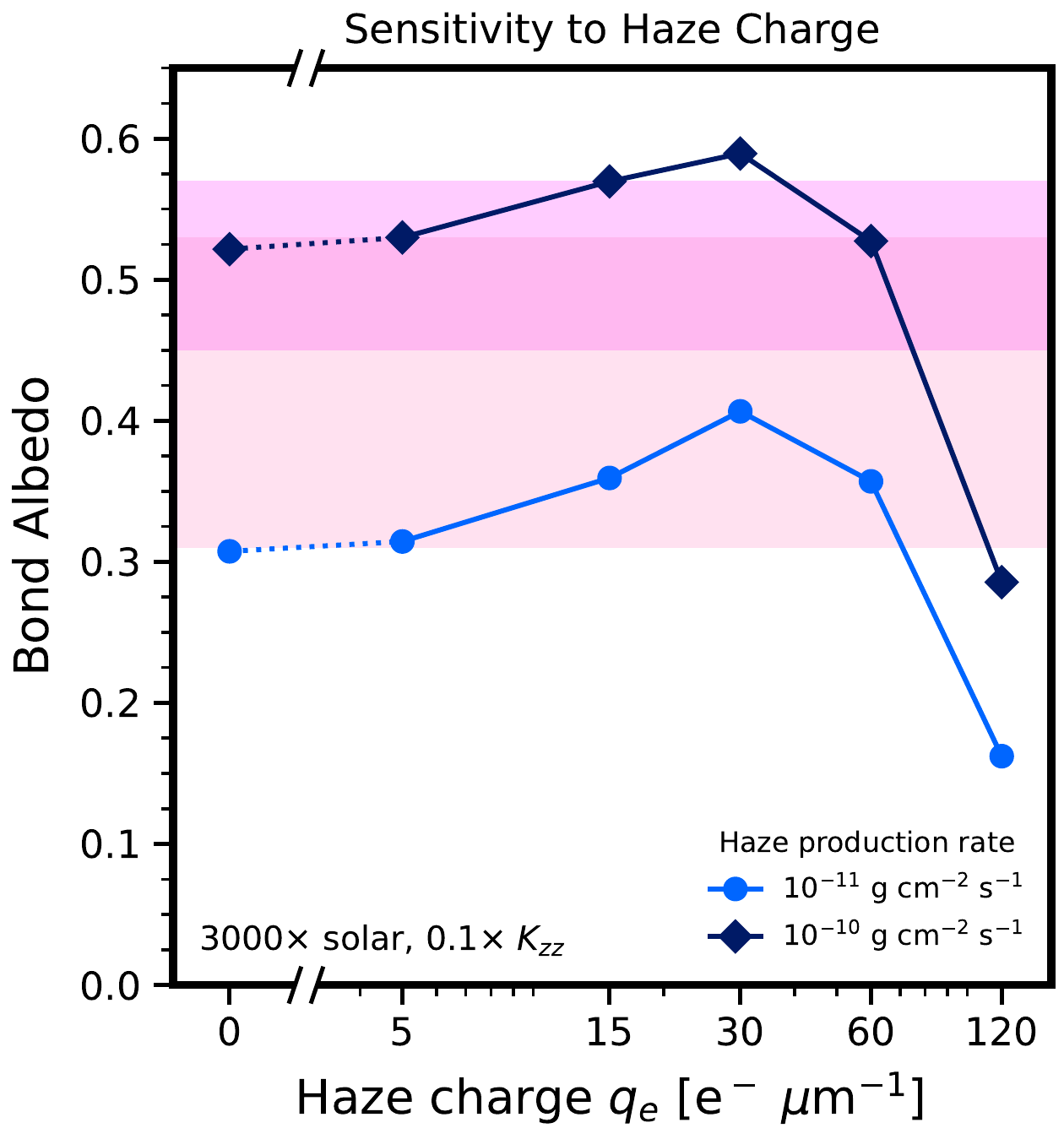}
    \caption{Bond albedo as a function of haze charge per unit particle radius, $q_e$, for our 3000$\times$ solar, 0.1$\times$ $K_{zz}$ simulations at haze production rates of $10^{-11}$ (circles) and $10^{-10}$ (diamonds) g cm$^{-2}$ s$^{-1}$. The uncharged case ($q_e = 0$) is shown left of the axis break. As in previous figures, shaded regions show the Bond albedo ranges inferred by \citet{kempton_miri} and \citet{Malsky_2025}.}
    \label{fig:bond_albedo_charge}
\end{figure}

Our microphysical modeling also assumes electrically neutral haze particles, as is common in exoplanet haze models. In Solar System atmospheres, however, haze particles are thought to be charged, with charges per unit particle radius, $q_e$, of $\sim$15 e$^-$ $\mu$m$^{-1}$ inferred for Titan \citep{lavvas_2010_titan_constraints} and $\sim$30--60 e$^-$ $\mu$m$^{-1}$ for Pluto \citep{gao_pluto_17}. The resulting electrostatic repulsion suppresses coagulation, and \citet{inai_26} recently showed that this can significantly reduce haze particle sizes on warm exoplanets for charges $\gtrsim$10--20 e$^-$ $\mu$m$^{-1}$ --- particularly for scattering hazes under weak vertical mixing, the regime of our models that best match GJ 1214 b's Bond albedo. To assess the sensitivity of our results to haze charging, we rerun our 3000$\times$ solar, 0.1$\times$ $K_{zz}$ simulations at haze production rates of $10^{-11}$ and $10^{-10}$ g cm$^{-2}$ s$^{-1}$ with the Coulomb correction factor of \citet{pruppacherMicrophysicsCloudsPrecipitation2010} applied to haze--haze coagulation, with vertically constant values of $q_e$ from 5--120 e$^-$ $\mu$m$^{-1}$. This prescription has previously been adopted for Titan's and Pluto's hazes \citep{lavvas_2010_titan_constraints, gao_pluto_17}, as well as by \citet{inai_26}. We show the resulting Bond albedos in Figure~\ref{fig:bond_albedo_charge}, and the corresponding haze particle size distributions in Appendix~\ref{app:charged_haze}.

Charges of $\sim$5 e$^-$ $\mu$m$^{-1}$ have a negligible impact on the Bond albedo, changing $A_B$ by $<$0.01 (Figure~\ref{fig:bond_albedo_charge}). Meanwhile, moderate charges of $\sim$15--30 e$^-$ $\mu$m$^{-1}$ raise $A_B$ by up to $\sim$0.1 at 30 e$^-$ $\mu$m$^{-1}$, as suppressed coagulation in the reflecting layer near 1--10 mbar produces smaller but more numerous particles that collectively scatter more light (Figure~\ref{fig:charged_haze_psd}). At larger charges, however, stronger Coulomb repulsion suppresses coagulation throughout the atmosphere, and by 120 e$^-$ $\mu$m$^{-1}$ the haze particles in the reflecting layer remain $\lesssim$0.1 $\mu$m --- too small to scatter efficiently in the near-infrared, where GJ 1214's stellar emission peaks. As a result, $A_B$ falls to 0.16 and 0.29 for haze production rates of $10^{-11}$ and $10^{-10}$ g cm$^{-2}$ s$^{-1}$, respectively, roughly half the values of our uncharged models. Thus, for charges comparable to those inferred for Titan and Pluto, charging increases the Bond albedo of our hazy models, while very highly charged hazes may instead reduce it. We note that the charging of exoplanet hazes remains highly uncertain, and that the Coulomb correction depends only on the magnitude of the charge, such that these results apply equally to positively charged hazes. Self-consistently modeling haze charging, which depends on the local ionization environment, is beyond the scope of this work.

\subsection{How realistic is the high haze production rate?}
\label{sec:haze_production}

We find that haze production rates in the range of $10^{-11}$ g cm$^{-2}$ s$^{-1}$ are sufficient for explaining the available observations of GJ 1214 b. This is notably a few orders of magnitude lower than those required by many previous analyses of the JWST-era transmission spectrum \citep[e.g.][]{gao23, ohno_24_gj1214b}, which broadly inferred haze production rates $> 10^{-10}$ and $> 10^{-8}$ g cm$^{-2}$ s$^{-1}$ respectively. While rates $\sim 10^{-11}$ g cm$^{-2}$ s$^{-1}$ are higher than those estimated using photolysis rates of hydrocarbon and nitrile species \citep[e.g.][]{kawashima_2018,lavvas_2019}, they are well-predicted by models that also consider contributions by sulfur-bearing species such as OCS \citep[e.g.][]{ohno_24_gj1214b, lavvas2024}. Thus, our results may suggest that sulfur-bearing species play a key role along the pathways to haze formation on sub-Neptunes like GJ 1214 b, as has been hinted by lab experiments \citep{chao_he_sulfur}. 

Our Bond albedo calculations may inform the validity of high haze production rates. To explore this, we extend our 3000$\times$ solar simulations to haze production rates of $10^{-9}$ and $10^{-8}$ g cm$^{-2}$ s$^{-1}$ (Figure~\ref{haze_type_figure}). As GCM simulations with haze radiative feedback are not available above $10^{-10}$ g cm$^{-2}$ s$^{-1}$ \citep{maria_sn_hazes}, these simulations adopt the temperature-pressure profile of the $10^{-10}$ g cm$^{-2}$ s$^{-1}$ GCM, and thus do not capture the thermal response to the additional haze. For tholin-like hazes, the Bond albedo continues to rise with haze production rate, reaching $\sim$0.63--0.66 at $10^{-8}$ g cm$^{-2}$ s$^{-1}$, exceeding the upper bounds of the ranges inferred by \citet{kempton_miri} and \citet{Malsky_2025} above $\sim$(1.5--6)$\times10^{-10}$ g cm$^{-2}$ s$^{-1}$ for 0.1$\times$ and 1$\times$ $K_{zz}$, and $\sim$(3--5)$\times10^{-9}$ g cm$^{-2}$ s$^{-1}$ for 10$\times$ $K_{zz}$, largely independent of contact angle. Taken at face value, haze production rates $\gtrsim10^{-8}$ g cm$^{-2}$ s$^{-1}$ would therefore produce Bond albedos above the observed range for all mixing strengths we consider, unless GJ 1214 b's hazes are more absorbing than tholins; the \citet{he_23_hazes} haze analog, for example, remains within the range of \citet{Malsky_2025} up to $10^{-8}$ g cm$^{-2}$ s$^{-1}$ (Section~\ref{sec:haze_type}). Given these caveats --- as well as the sensitivity of the Bond albedo to haze charging (Section~\ref{sec:haze_charging}) --- we do not consider this a firm upper limit, but note that GJ 1214 b's Bond albedo may help break degeneracies between haze production rate and composition in future analyses.

It is also possible that current models of exoplanet haze production are missing key mechanisms that modulate haze production. For example, the results of \citet{nakajima_conductivity_magma} suggest that dynamos an order of magnitude stronger than Earth may persist on sub-Neptunes due to an interior magma ocean. Interactions (possibly dynamical in nature) with a magnetosphere thus generated may enhance haze production, as has been suggested to explain the UV-dark ovals near Jupiter's poles \citep{tsubota_uvdark_polar_ovals}. Understanding whether similar mechanisms or ion-chemistry effects \citep[e.g.][]{lavvas_titan_ionosphere, lavvas_k218b} modulate aerosol formation and growth on sub-Neptunes---including through particle charging (Section~\ref{sec:haze_charging})---may present an exciting avenue for future work. 

\subsection{Effects of Stellar Type} \label{stellar_type_dependence}

Owing to our focus on explaining GJ 1214 b's observational properties, we assumed GJ 1214's stellar spectrum for all reflected-light calculations in this paper. As an M4.5 dwarf, GJ 1214's relatively low effective temperature leads it to emit the bulk of its energy in the near-infrared. As such, a high geometric albedo in the near-infrared for GJ 1214 b is required to elevate its Bond albedo (Equation \ref{bond_albedo_equation}), which is generated when the haze production rate is high. GJ 1214 b's Bond albedo's strong dependence on its near-infrared geometric albedo is also why cloud-haze interactions generally do not have a significant impact, as the changes they impart are stronger in the visible (Figure \ref{fig:cloud_haze_interactions_geometric_albedo_spectra}), and why highly charged hazes, whose particles are too small to scatter efficiently in the near-infrared, lower the Bond albedo (Section~\ref{sec:haze_charging}).

\begin{figure}
    \centering
    \includegraphics[width=1.0\linewidth]{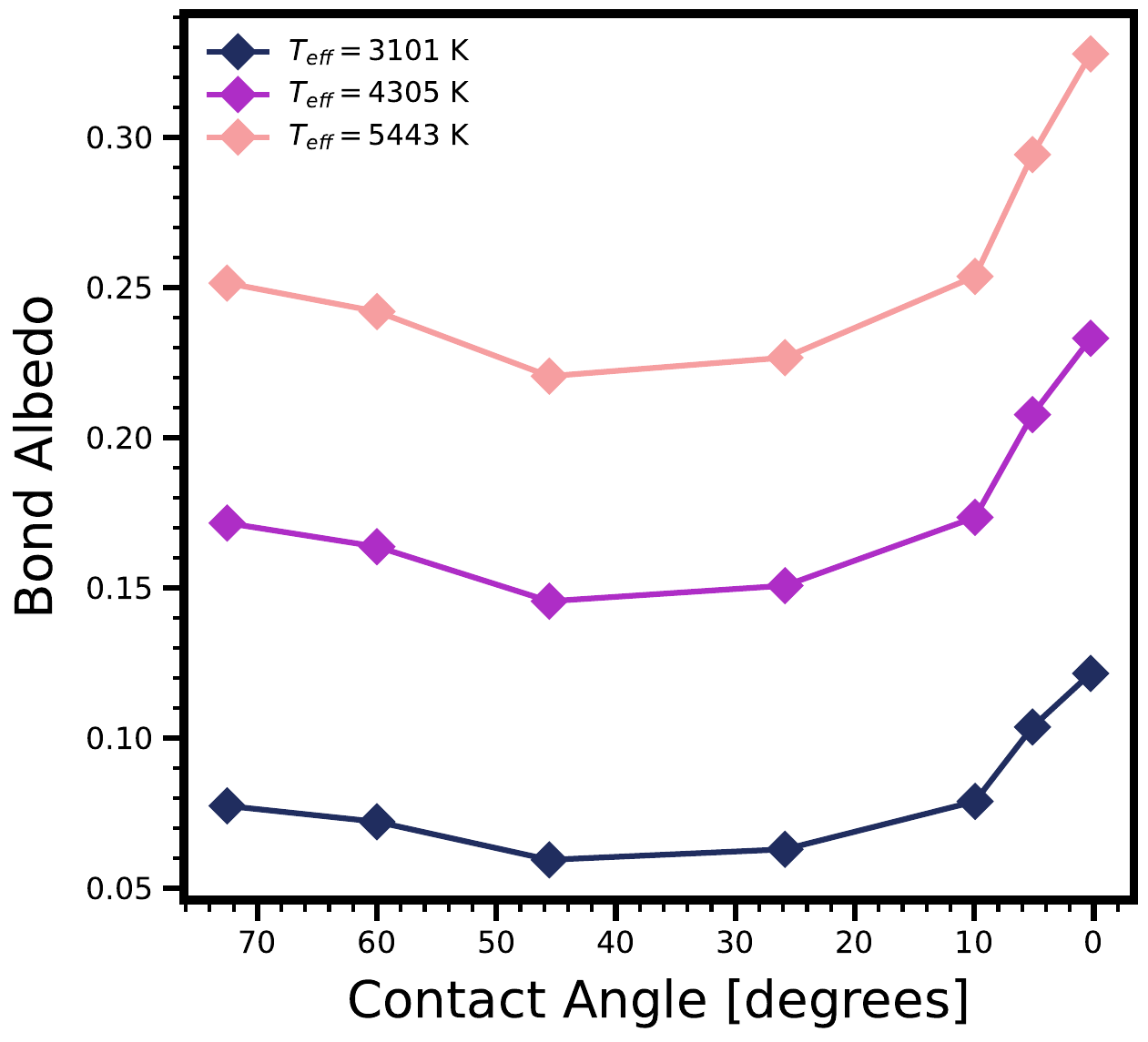}
    \caption{Bond albedo as a function of contact angle for our 3000 $\times$ solar simulations with $10\times K_{zz}$ and a haze production rate of $10^{-11}$ g cm$^{-2}$ s$^{-1}$ for three stellar effective temperatures: 3101 K, 4305 K, and 5443 K. }
    \label{fig:stellar_type_bond_albedo}
\end{figure}

Let us now briefly consider a case where the host star is e.g. a G-type star. Here,  a much larger fraction of the incident stellar energy is deposited at shorter wavelengths in the optical. The planet's Bond albedo in this case will thus primarily depend on the optical geometric albedo spectrum rather than the near-infrared. Since clearer atmospheres have significantly higher geometric albedos in the optical (e.g. Figures \ref{fig:3000xsolar_0.1xkzz_geometric_albedo_spectra} and \ref{fig:100xsolar_all_kzz_geometric_albedo_spectra}), it may be possible to achieve high Bond albedos with smaller haze production rates or stronger vertical mixing for warm sub-Neptunes orbiting hotter stars as compared to M-dwarfs like GJ 1214. For the same reason, cloud-haze interactions will likely exert a larger impact on the Bond albedo of GJ 1214 b-like planets around hotter G-stars than M-dwarfs, as illustrated by Figure \ref{fig:stellar_type_bond_albedo}. Understanding how aerosols affect sub-Neptune reflected light and energy balance across a wide range of host star types presents a ripe avenue for future work.

\subsection{What is the vertical mixing strength on GJ 1214 b?}

\begin{figure*}
    \centering
    \includegraphics[width=1\linewidth]{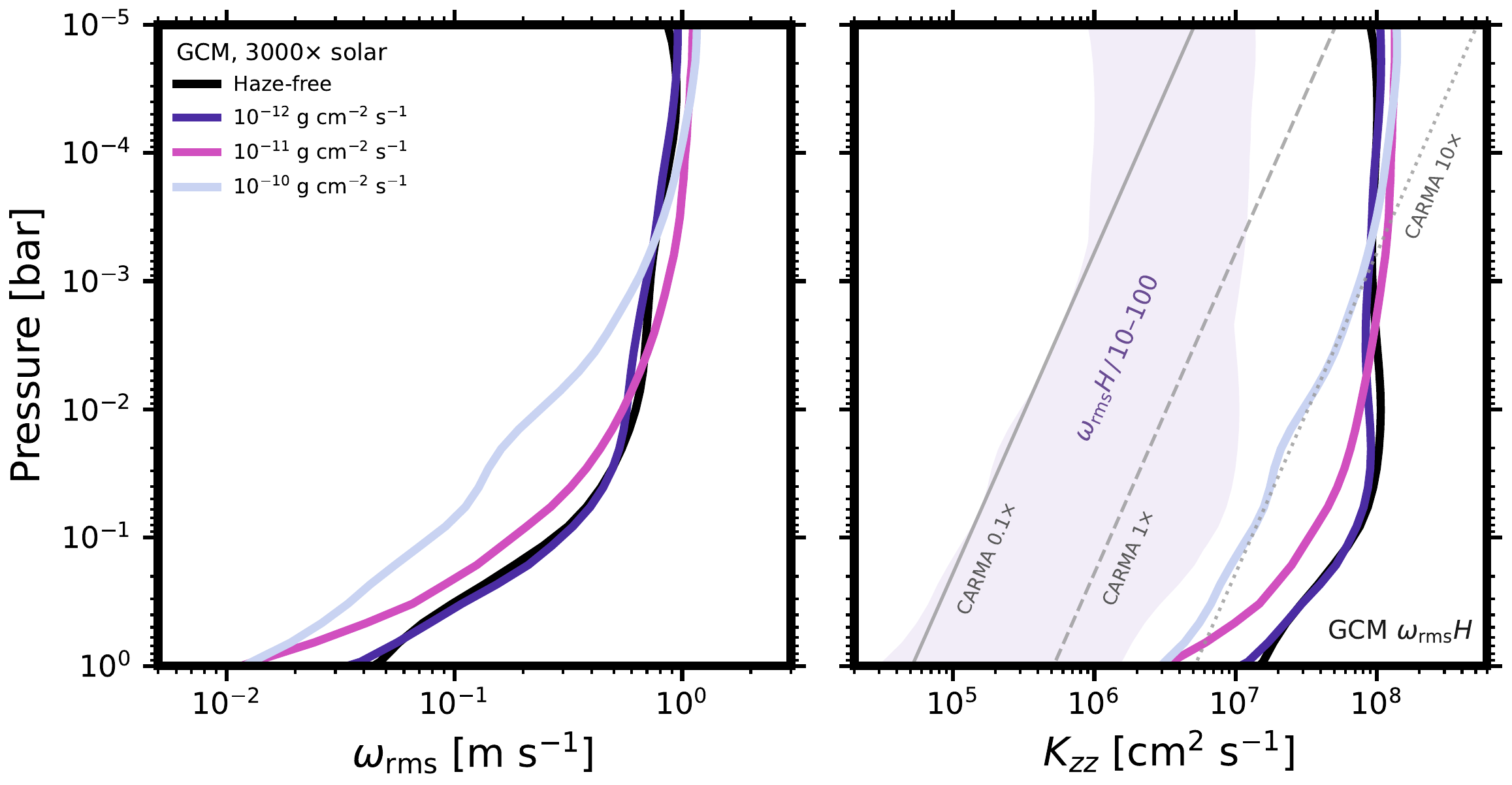}
    \caption{\textit{Left:} Root-mean-square vertical velocities from the 3000$\times$ solar GCMs of \citet{maria_sn_hazes}, averaged over $\pm20^\circ$ of the equator, for the haze-free case and haze production rates of $10^{-12}$--$10^{-10}$ g cm$^{-2}$ s$^{-1}$ (assuming tholin refractive indices for the haze). \textit{Right:} The corresponding mixing-length estimates $K_{zz} \sim \omega_{\mathrm{rms}} H$ (colored lines), compared to the 0.1$\times$, 1$\times$, and 10$\times$ $K_{zz}$ profiles used in our \texttt{CARMA} simulations (grey lines). The shaded region illustrates $\omega_{\mathrm{rms}}H$ reduced by factors of 10--100, as mixing-length estimates tend to overestimate the effective vertical transport of tracers \citep[e.g.][]{parmentier2013}.}
    \label{fig:wrms_haze}
\end{figure*}

Our results reveal that aerosols on GJ~1214~b respond dramatically to changes in vertical mixing strength. Our $0.1 \times K_{zz}$ profiles are preferred for explaining both the elevated Bond albedo and the flat panchromatic transmission spectrum. For a $3000\times$ solar metallicity composition, this corresponds to $K_{zz}$ values rising from $10^{5}$ cm$^{2}$ s$^{-1}$ at 1 bar to $\sim 10^{7}$ cm$^{2}$ s$^{-1}$ at $10^{-6}$ bar --- slightly lower than, but within a factor of 10 of, the $K_{zz}$ estimated for a pure H$_2$O atmosphere by \citet{charnay_mixing}. Our $K_{zz}$ profiles can also be compared directly to mixing-length estimates from the GCMs of \citet{maria_sn_hazes}, $K_{zz} \sim \omega_{\mathrm{rms}} H$, where $\omega_{\mathrm{rms}}$ is the root-mean-square vertical velocity and $H$ the pressure scale height (Figure~\ref{fig:wrms_haze}). These estimates are $\sim$10$^{7}$--10$^{8}$ cm$^{2}$ s$^{-1}$, such that our $0.1\times K_{zz}$ profiles lie $\sim$10--30$\times$ below $\omega_{\mathrm{rms}} H$ at $10^{-5}$ bar and $\sim$100$\times$ below at $10^{-3}$--$10^{-1}$ bar. However, $\omega_{\mathrm{rms}} H$ is known to overestimate the effective vertical transport of tracers --- \citet{parmentier2013} found that it exceeds the tracer-derived $K_{zz}$ by two orders of magnitude in GCMs of HD 209458b. Given this offset and the higher mean molecular weight of our 3000$\times$ solar composition, the mixing strengths implied by our $0.1\times K_{zz}$ profiles are physically plausible for GJ 1214 b.

We further note that the impact of haze radiative feedback on the strength of vertical mixing has not been studied yet in the context of sub-Neptunes and high-mean-molecular-weight atmospheres. \citet{maria_sn_hazes} found that for a metallicity of 3000$\times$~solar, the atmospheric circulation transitions from a pattern with three jets (one equatorial, one at high latitudes in each hemisphere) to a single equatorial jet between a haze production rate of $10^{-11}$ and $10^{-10}$~g~cm$^{-2}$~s$^{-1}$---the range of haze production rates most consistent with observations of GJ~1214~b. In their simulations, haze radiative feedback modestly increases $\omega_{\mathrm{rms}}$ above $\sim$10$^{-3}$ bar at $10^{-11}$~g~cm$^{-2}$~s$^{-1}$, but reduces it by up to a factor of $\sim$3 between $10^{-2}$ and 1 bar at $10^{-10}$~g~cm$^{-2}$~s$^{-1}$ (Figure~\ref{fig:wrms_haze}). Thus, haze radiative feedback may even reduce vertical mixing. However, we caution that further work on how aerosol radiative feedback affects vertical mixing in sub-Neptunes using tracer-based models is needed.

\subsection{Implications for the interior structure of GJ~1214~b}

The high atmospheric metallicities favored by both our and previous modeling of GJ 1214 b’s transmission spectrum of 1000--3000$\times$ solar \citep{ohno_24_gj1214b} present a tension with our understanding of GJ 1214\,b’s formation and interior structure. For a planet of GJ 1214\,b’s measured mass and radius ($M_p = 8.41\,M_\oplus$, $R_p = 2.73\,R_\oplus$), envelope mean molecular weights consistent with such high metallicities ($\mu \gtrsim 16$\,amu) require ice-to-rock mass ratios $\gg 1$ to reproduce the observed radius within standard layered interior models \citep{nixon_2024_gj1214b}, pushing into regimes that are challenging to explain from a planet formation standpoint \citep{leger_waterworlds_2004,burn_2024,venturini_2024}. Even more, interior structure modeling has been performed accounting for the expected high abundances of carbon-bearing species on GJ 1214\,b \citep{schlawin_24_gj1214b}, which could more than double the mean molecular weight compared to the previously-considered H/He/H$_2$O compositions in interior models, further aggravating this problem.

Recent work has begun to revise this picture by accounting for silicate-hydrogen and water-hydrogen miscibility beyond the previously assumed fully 
layered interior structure \citep{young_differentiation_2025,rogers_redefining_2025,gupta_miscibility_2025,piauletghorayeb_miscibility_2026,howard_possibility_2025,arevalo_2026}. The tension between interior models and the inferred atmospheric metallicity for GJ 1214 may be partially alleviated by delayed mantle cooling \citep{arevalo_2026}, but has not yet been applied in the context of the high metallicities and mean molecular weights relevant for GJ 1214\,b's evolution. Our results add a new dimension to this picture. The haze production rates of $\dot{\Sigma} \sim 10^{-11}$--$10^{-10}$\,g\,cm$^{-2}$\,s$^{-1}$ that, under moderately weak vertical mixing, simultaneously reproduce GJ 1214\,b’s Bond albedo and flat panchromatic transmission spectrum in our microphysical framework are high, but within the range predicted by photochemical models \citep[e.g.][]{lavvas2024,ohno_24_gj1214b}, and do not require the values of $> 10^{-10}$--$10^{-8}$\,g\,cm$^{-2}$\,s$^{-1}$ inferred by previous analyses of the observations  \citep[e.g.][]{gao23, ohno_24_gj1214b}.

Separately, the high-altitude haze layer predicted in our microphysical framework raises the photosphere to substantially lower pressures than in a clear atmosphere. To provide one example, the pressure probed in transmission at 1.4\,$\mu$m for 3000$\times$ solar metallicity moves from $\sim 10^{-3}$\,bar in the clear case to $\sim 5 \times 10^{-5}$\,bar for a haze production rate of $10^{-10}$\,g\,cm$^{-2}$\,s$^{-1}$, a shift that needs to be propagated through interior structure models. Properly accounting for the transit radius pressure level set by microphysical aerosol models, rather than assuming a clear or simply parametrized atmosphere, may prove to be an important ingredient in assessing whether the atmospheric metallicities required to explain GJ 1214\,b’s spectrum can be reconciled with its bulk composition and our understanding of planet formation.

\subsection{Comparison to \cite{lavvas2024}}
Recent work by \citet{lavvas2024} (hereafter L24) also modeled the coupled microphysics of clouds and hazes in the atmosphere of GJ 1214 b, providing a highly relevant point of comparison to this work. Although both studies model similar microphysics with a bin-scheme treatment, our modeling approach differs from L24 in a few ways: 
\begin{enumerate}
    \item L24 assumed an efficiently nucleating environment, examining only a single case with an equivalent contact angle of $5.9\degree$, following the method of \citet{arfaux_cloudhaze}. In comparison, we look at a wide range of contact angles from 179.7 $\degree$ to 0.3$\degree$. Our 5.1$\degree$ simulations are most comparable to theirs.
    
    \item We test haze production rates from $10^{-15}$ to $10^{-10}$ g cm$^{-2}$ s$^{-1}$ for all metallicities whereas L24 look at two haze production rates near the higher end of this range: $1$ and $3 \times 10^{-11}\ \text{g cm}^{-2}\text{s}^{-1}$.
    
    \item In this work, we vary vertical mixing by three orders of magnitude, whereas L24 examine one choice of $K_{zz}$. For comparison, our fiducial (1$\times$) $K_{zz}$ profiles are slightly higher than L24 (Lavvas, priv. communication).
    
    \item While we only model KCl clouds, L24 further model NaCl and Na$_2$S clouds as well. Though Na$_2$S forms in much lower abundances to KCl, NaCl forms in comparable abundances to KCl. 
\end{enumerate} With these differences in mind, we now examine how our results compare to those of L24. 

Our inference of 3000$\times$ solar metallicity models with haze production rates $\sim 10^{-11}$ to $10^{-10}$ g cm$^{-2}$ s$^{-1}$ as most consistent with GJ 1214 b's transmission spectrum qualitatively agrees with L24's finding that haze production rates $\sim10^{-11}$ g cm$^{-2}$ s$^{-1}$ in an atmosphere with [M/H] $\sim 3.5$ are preferred\footnote{We note that L24 could not compare their model predictions to the JWST/NIRSpec measurements by \citet{schlawin_24_gj1214b} and \citet{ohno_24_gj1214b} since those observations were published after L24. }. However, while L24's models produce Bond albedos $< 0.2$ for these high metallicities (their Figure 6), our simulations produce values up to $\sim 0.5$ (Figures \ref{fig:bond_albedo_vs_haze} and \ref{fig:bond_albedo_contact_angle}) that are consistent with the inferred values \citep{kempton_miri,Malsky_2025}. The higher albedos we achieve are likely caused by the fact that our 0.1 $\times$  $K_{zz}$ simulations have weaker mixing than L24's simulations, promoting haze growth and increasing reflectivity. 

Differences in the adopted haze optical constants likely also contribute. The exoplanet haze analog used by L24 has a lower single-scattering albedo than Titan tholin at near-infrared wavelengths, and at comparable mixing strengths --- our 1$\times$ $K_{zz}$ profiles are slightly more vigorous than those of L24 --- our 3000$\times$ solar tholin models with a haze production rate of $10^{-11}$ g cm$^{-2}$ s$^{-1}$ yield $A_B \approx 0.19$, compared to $\approx$0.12 for L24 at [M/H] $\approx 3.5$. Adopting the more absorbing optical constants of \citet{he_23_hazes} lowers our Bond albedo to $\approx$0.15 (Section~\ref{sec:haze_type}; Figure~\ref{haze_type_figure}), closer to L24's value. Thus, our results and those of L24 agree qualitatively that hazes are the likely driver of GJ 1214 b's high Bond albedo and flat transmission spectrum, rather than clouds.

\subsection{Limitations and Future Directions}

One limitation of our approach is the absence of self-consistent aerosol radiative feedback in \texttt{CARMA}. Such feedback plays a key role in regulating the energy balance and thermal emission of GJ 1214 b — the same thermal emission from which its Bond albedo was measured. Future work that incorporates these effects within bin-scheme microphysical models like \texttt{CARMA} will improve our ability to draw inferences from thermal emission and phase curve observations.

A second limitation is that atmospheric mixing and aerosol dynamics are fundamentally three-dimensional processes, which 1-D models such as ours may fail to capture. \citet{diana2D} illustrated this with pseudo-2D microphysical simulations of cloud formation for hot Jupiters spanning 1000–2000 K in equilibrium temperature, finding that both total and upper-atmosphere cloud mass were significantly higher in 2D models than in their 1D counterparts, owing to the important role of horizontal advective mixing in setting cloud properties. Whether horizontal advection plays a similarly important role for sub-Neptunes like GJ 1214 b remains an open question and ripe for future work. Relatedly, our models assume a horizontally uniform atmosphere: both our microphysical and reflected-light calculations adopt a single horizontally averaged column from the GCMs of \citet{maria_sn_hazes}, and our phase integrals are computed for a homogeneous sphere. However, GJ 1214 b's dayside is substantially hotter than its nightside, which may suppress KCl condensation, and hence cloud-haze interactions, in the regions that dominate the reflected light. Three-dimensional circulation can also redistribute hazes horizontally, altering the shape of the reflected-light phase curve and hence $q$. Although GCMs of hazy hot Jupiters suggest relatively uniform dayside haze distributions \citep{maria_23_haze_feedback}, quantifying these effects for GJ 1214 b will require coupling bin-scheme microphysics to two and three-dimensional circulation models.

\section{Summary \& Conclusions} \label{sec:conclusions}

In this work, we examined how microphysical clouds and hazes affect the geometric and Bond albedos of warm sub-Neptunes, with the aim of explaining GJ 1214 b's puzzling observed properties. Our main conclusions are as follows:

\begin{enumerate}
    \item Weak vertical mixing and high haze production rates promote haze coagulative growth to large particle sizes, driving a Mie scattering transition that produces substantially elevated geometric albedos in the near-infrared near $1 \mu$m. 

    \item Under strong vertical mixing, cloud-haze interactions drive substantial changes in the geometric albedo spectrum, particularly at wavelengths $<1$ $\mu$m. Moderate contact angles reduce albedo via haze wet-removal, while small contact angles $\theta \lesssim 25\degree$ trigger a cloud-enhancement regime in which heterogeneously nucleated high-altitude KCl clouds raise the albedo significantly. These effects are strongly suppressed under weak vertical mixing.

    \item The phase integral $q$ is crucial for accurately computing a planet's Bond albedo, yet is often neglected. We have implemented functionality to compute a $q$-aware Bond albedo in \texttt{PICASO}, requiring reflected-light spectra across a range of phases. For the aerosol-rich sub-Neptune atmospheres studied in this work, we find $q \gtrsim 1.5$, meaning that neglecting $q$ systematically underestimates $A_B$.

    \item GJ 1214 b's Bond albedo of $\sim0.45$ can be reproduced by $3000\times$ solar metallicity atmospheres with moderately weak vertical mixing $\sim$ $10^{5}$--$10^7$ cm$^{2}$ s$^{-1}$ (our $0.1\times K_{zz}$ profiles at this metallicity) and haze production rates of $10^{-11}$--$10^{-10}$ g cm$^{-2}$ s$^{-1}$, via near-infrared brightening driven by large haze particles. Crucially, this is achievable with standard Titan-like tholin optical properties \citep{Khare_tholins} — invoking a `maximally reflective' haze is not required.
    
    \item Unlike vertical mixing and haze production rate, atmospheric metallicity does not strongly influence geometric or Bond albedos directly — models spanning $1$ to $3000\times$ solar metallicity can all produce $A_B$ values consistent with observations of GJ 1214 b. 
    
    \item Although cloud-haze interactions can raise $A_B$ for GJ 1214 b, the magnitude of this effect in even the most favorable conditions is too small to explain the measured value. This is partly because the associated geometric albedo changes occur primarily in the optical rather than near $\sim 0.96$ $\mu$m where GJ 1214's stellar emission peaks, limiting their contribution to $A_B$.

    \item The $3000\times$ solar metallicity models that reproduce GJ 1214 b's Bond albedo simultaneously fit its panchromatic transmission spectrum, while lower metallicity models fail this joint constraint. This dual consistency strengthens the case for an extremely metal-rich atmosphere on GJ 1214 b.

    \item More broadly, we reveal that haze particle charging can strongly shape the reflected light of hazy exoplanets. Charging suppresses coagulation through Coulomb repulsion, which limits haze particle growth. At high haze production rates, charging has a non-monotonic effect on Bond albedo --- moderate charges ($\sim$15--30 e$^-$ $\mu$m$^{-1}$) raise $A_B$ by up to $\sim$0.1, while strong charging (120 e$^-$ $\mu$m$^{-1}$) roughly halves it relative to the uncharged case. Haze charging is therefore an important and poorly constrained factor when inferring haze properties from Bond albedos.

\end{enumerate}

We have presented one viable explanation for GJ 1214 b's elevated Bond albedo and flat panchromatic transmission spectrum, grounded in standard tholin optical properties rather than exotic haze compositions. As facilities such as \texttt{Lazuli} \citep[e.g.][]{lazuli_roy}, the \texttt{ELT}, and the \texttt{GMT} \citep[e.g.][]{males_gmag_aox} extend reflected light observations into the sub-Neptune regime, the interplay between atmospheric chemistry, aerosol microphysics, and vertical mixing will become an increasingly essential ingredient in interpreting those observations. GJ 1214 b, as the first sub-Neptune with a measured Bond albedo, offers a valuable template for that work.

\begin{acknowledgments}

We would like to thank the anonymous reviewer for an insightful report that improved the quality of this manuscript, as well as Panayotis Lavvas, Eliza Kempton, Michael Zhang, Jacob Bean, Wolf Cukier, Chris Wirth, Dominic Samra, and the broader UChicago Exoplanet Atmospheres group for helpful exchanges. This work benefited from the 2025 and 2026 Exoplanet Summer Programs in the Other Worlds Laboratory (OWL) at the University of California, Santa Cruz, a program funded by the Heising-Simons Foundation and NASA. VN acknowledges support from the National Science Foundation Graduate Research Fellowship under Grant No. DGE 2140001. MS was supported through a 51 Pegasi b fellowship by the Heising-Simons Foundation. C.P.-G. acknowledges support from the E. Margaret Burbidge Prize Postdoctoral Fellowship from the Brinson Foundation, and from the Suzuki Postdoctoral Fellowship. VN would also like to thank Rihanna for inspiring the short title of this paper. 

\end{acknowledgments}

\begin{contribution}

VN led the writing of this paper and the development of the coupled cloud-haze microphysical model. MS, DP, and PG co-led the development of the model and supervised the writing of this paper. MS also ran the GCM grid whose output was used to initialize our \texttt{CARMA} models. CPG helped with placing the atmospheric constraints in context with respect to interior structure modeling of GJ 1214 b, while helping edit the paper.

\end{contribution}

% %% Following the acknowledgments section, use the following syntax and the
% %% \facility{} or \facilities{} macros to list the keywords of facilities used 
% %% in the research for the paper.  Each keyword is check against the master 
% %% list during copy editing.  Individual instruments can be provided in 
% %% parentheses, after the keyword, but they are not verified.
% \facilities{HST(STIS), Swift(XRT and UVOT), AAVSO, CTIO:1.3m, CTIO:1.5m, CXO}


\software{\texttt{astropy} \citep{astropy2013, astropy2022}, \texttt{numpy} \citep{numpy2020}, \texttt{scipy} \citep{scipy2020}, \texttt{CARMA} \citep{turcoOneDimensionalModelDescribing1979, toonMultidimensionalModelAerosols1988, gao_benneke, diana_silicate}, \texttt{PICASO} \citep{batalha_picaso_2019, picas_3.0_mukherjee, mang_picaso4}, \texttt{pyMieScatt} \citep{pymiescat}}


\appendix \label{appendix}

\section{Haze Optical Properties and Full Bond Albedo Grid} \label{app:grid}

\begin{figure*}
    \centering
    \includegraphics[width=1.0\linewidth]{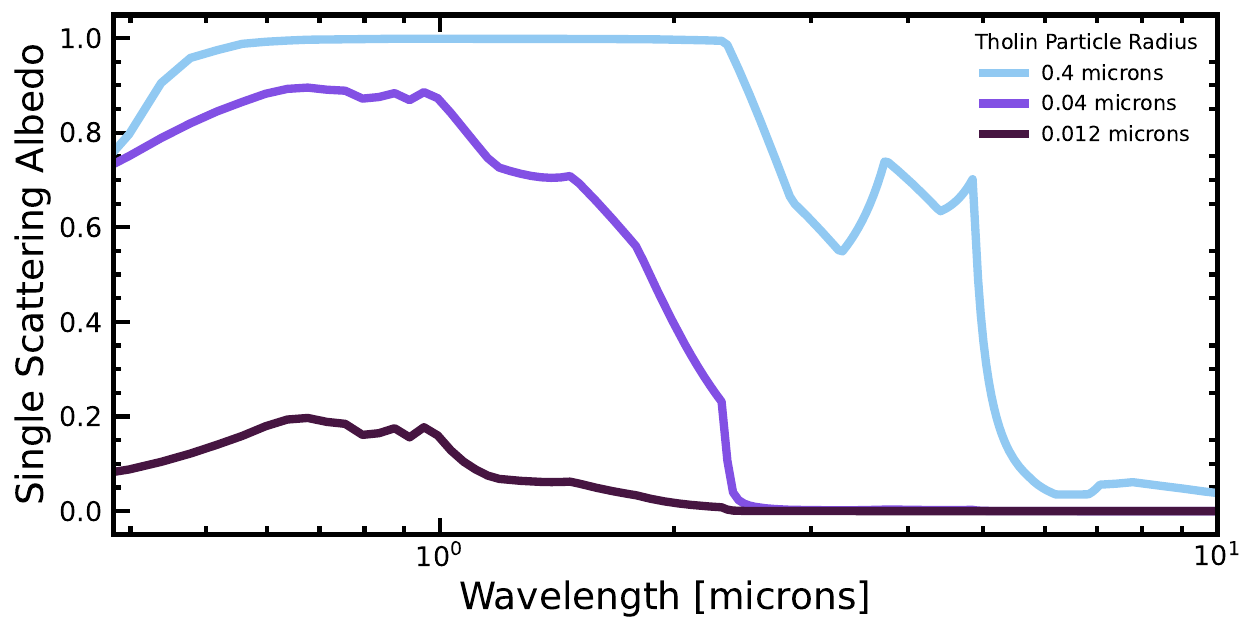}
    \caption{Single scattering albedo spectra for spherical tholin haze particles with radii of 0.4, 0.04, and 0.012 $\mu$m respectively. Larger particles exhibit significantly enhanced single scattering albedos over a wide range of wavelengths. }
    \label{fig:tholin_ssa_vs_size}
\end{figure*}

Figure \ref{fig:tholin_ssa_vs_size} shows the single scattering albedo of Titan-like tholin haze particles \citep{Khare_tholins} for three different particle sizes: 0.012, 0.04, and 0.4 $\mu$m. We find that larger haze particles maintain high single scattering albedos over a larger range of wavelengths. This essential trend is a major driver of the high near-infrared geometric albedos exhibited by simulations with large haze production rates and weak vertical mixing, since both increase haze coagulative growth. 

\begin{figure*}
    \centering
    \includegraphics[width=1.0\linewidth]{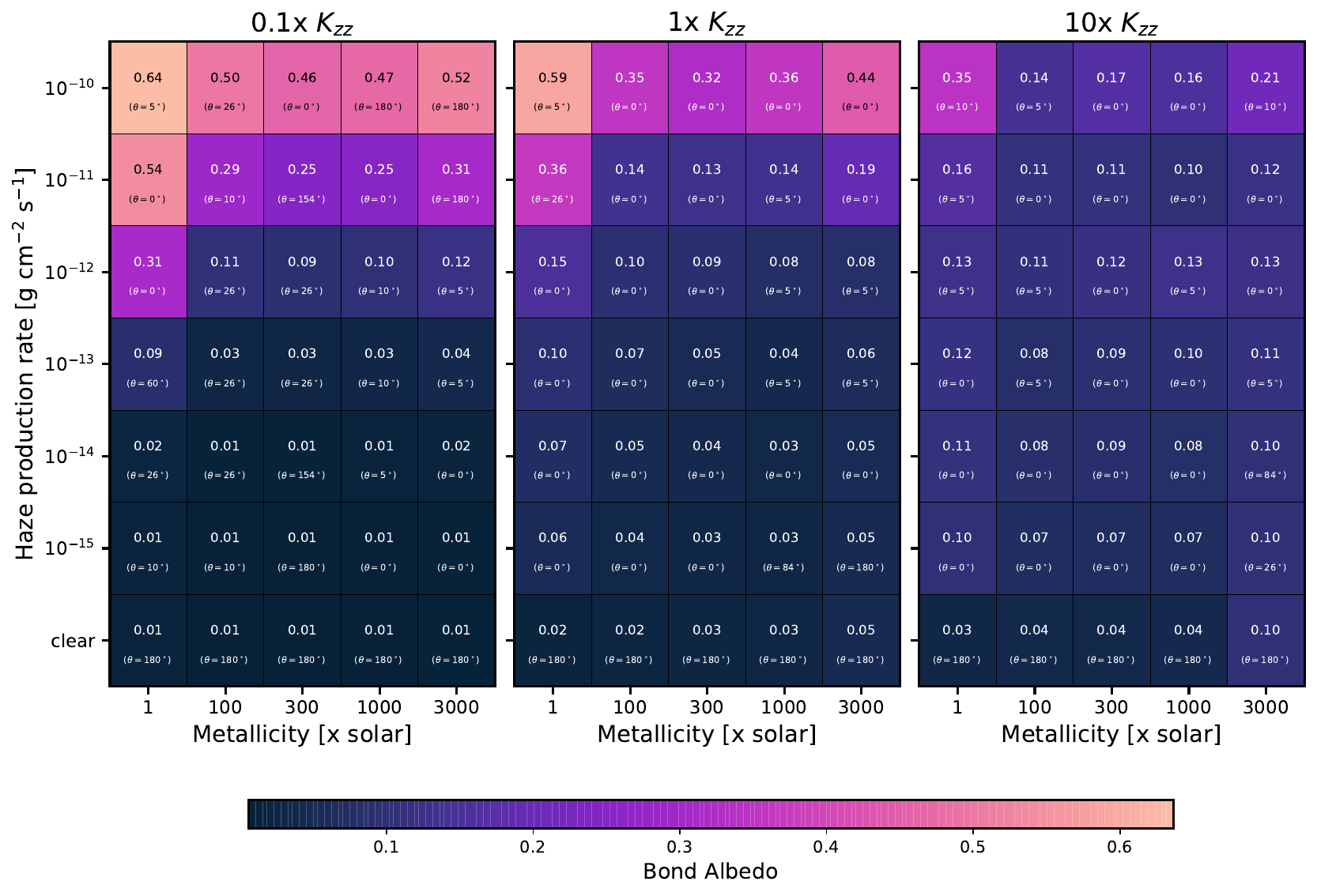}
    \caption{Maximal Bond albedo achieved for each combination of atmospheric metallicity and haze production rate across all values of contact angles considered in this work. The contact angle at which this maximum occurs is indicated inside each cell, whereas the three different panels show results for simulations with $K_{zz} =$ 0.1, 1, and 10x the fiducial profiles, although we note that the Bond albedo changes very little with contact angle for lower $K_{zz}$. }
    \label{fig:max_bond_albedo_vs_haze&met}
\end{figure*}

Figure \ref{fig:max_bond_albedo_vs_haze&met} shows the maximal Bond albedo achieved across contact angles for our grid of simulations across all metallicities, $0.1$--$10 \times K_{zz}$ profiles, and haze production rates from $10^{-15}$ to $10^{-10}$ g cm$^{-2}$ s$^{-1}$, in addition to a haze-free case. Haze production rates below $10^{-15}$ g cm$^{-2}$ s$^{-1}$ lead to near-identical Bond albedos as haze-free atmospheres. We note that the set of simulations in \citet{maria_sn_hazes} included a haze production rate $10^{-10}$ g cm$^{-2}$ s$^{-1}$ cases only for metallicities of 300x and 3000x solar. For the other cases, we used the P-T profiles from the $10^{-11}$ g cm$^{-2}$ s$^{-1}$ GCMs at the appropriate metallicity.

\section{Validation of the Bond Albedo Calculation} \label{app:tthg_old}

\subsection{Comparison of TTHG and Mie Phase Functions}
\label{app:tthg}

\begin{figure*}
    \centering
    \includegraphics[width=\linewidth]{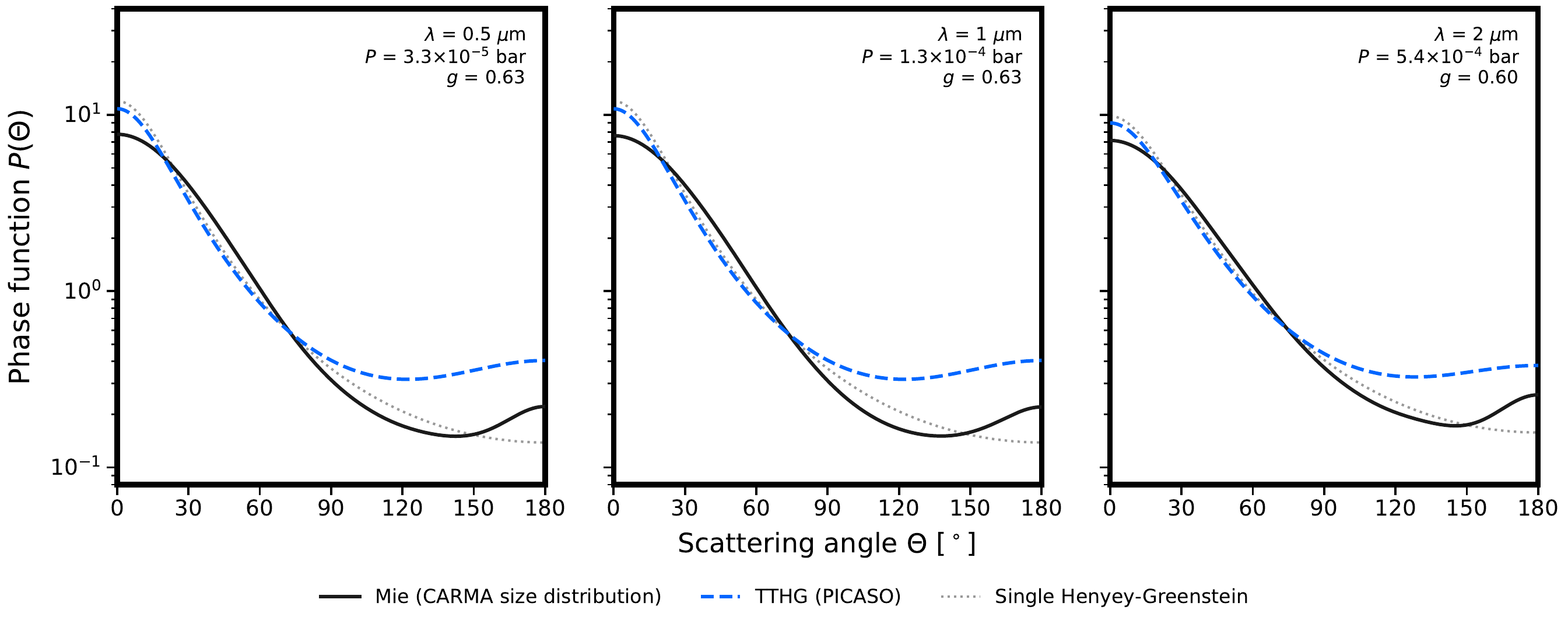}
    \caption{Single-scattering phase function $P(\Theta)$ of the haze in our 3000$\times$ solar, 0.1$\times$ $K_{zz}$, $10^{-10}$ g cm$^{-2}$ s$^{-1}$ model computed from Mie theory for the CARMA size distribution (black), compared to the TTHG phase function adopted in our reflected-light calculations (blue dashed) and a single Henyey-Greenstein function (grey dotted) with the same asymmetry parameter $g$. Panels show $\lambda$ = 0.5, 1, and 2 $\mu$m, each at the pressure where the aerosol optical depth at that wavelength reaches unity. Phase functions are normalized such that $\int P\,d\Omega = 4\pi$.}
    \label{fig:tthg_vs_mie}
\end{figure*}

In our reflected-light calculations, the aerosol single-scattering phase function is described by \texttt{PICASO}'s default TTHG prescription (Section~\ref{bond_albedo_calculations_subsection}), which depends only on the asymmetry parameter $g$ computed from Mie theory. To assess this approximation, we compute the full Mie phase function of the \texttt{CARMA} haze size distribution for our best-matching model (3000$\times$ solar, 0.1$\times$ $K_{zz}$, $10^{-10}$ g cm$^{-2}$ s$^{-1}$) at the levels where the aerosol optical depth reaches unity at 0.5, 1, and 2 $\mu$m (Figure~\ref{fig:tthg_vs_mie}). For a given refractive index, the asymmetry parameter is set mainly by the size parameter $x = 2\pi r/\lambda$: it is near zero in the Rayleigh limit ($x \ll 1$) and increases toward strongly forward scattering once particles become comparable to or larger than the wavelength. Because longer wavelengths probe deeper layers containing proportionally larger particles (effective radii of $\approx$0.16, 0.29, and 0.56~$\mu$m at the $\tau = 1$ levels for 0.5, 1, and 2~$\mu$m), $\lambda/r_{\rm eff}$ stays nearly constant ($\approx$3.2--3.6, i.e., $x \approx 1.8$--2.0), so all three cases have similar asymmetry parameters ($g \approx 0.6$). By construction, the TTHG and Mie phase functions share the same $g$. The TTHG function captures the forward-scattering lobe that dominates the scattered light, agreeing with the Mie phase function to within $\sim$30\% between $\sim$20$^\circ$ and 80$^\circ$, though it overestimates the forward peak itself by $\sim$30--40\%. At larger scattering angles, however, the TTHG backward-scattering term overcorrects, overestimating the phase function by up to a factor of $\sim$2 at $\Theta \sim 90$--150$^\circ$ and placing $\sim$17\% of the scattered light into the backward hemisphere, compared to $\sim$10\% for the Mie phase function. 

To estimate the impact of this approximation, we recompute the multi-phase reflected-light spectra of four representative 3000$\times$ solar models with the TTHG backward-scattering term removed, i.e., a single Henyey-Greenstein phase function with the same $g$, which places $\sim$11\% of the scattered light into the backward hemisphere and thus closely matches the Mie phase function in this respect. Removing the backward lobe lowers the geometric albedo near 1 $\mu$m but raises $q$, such that the two effects partially compensate: the Bond albedo decreases by only 2--5\% ($\leq$0.013 in absolute terms), from 0.52 to 0.51 for our best-matching model (0.1$\times$ $K_{zz}$, $10^{-10}$ g cm$^{-2}$ s$^{-1}$). The TTHG approximation therefore slightly overestimates our Bond albedos, but does not affect our conclusions.

\subsection{Comparison to GCM Bond Albedos} \label{app:gcm_albedo}

As a second check on our calculated Bond albedos, we compare to the GCMs of \citet{maria_sn_hazes}, in which the Bond albedo is computed from the full three-dimensional reflected-light phase curve. For their tholin-haze simulations at 100--3000$\times$ solar metallicity and haze production rates of $10^{-11}$--$10^{-10}$ g cm$^{-2}$ s$^{-1}$, the ratio of the Bond albedo to the stellar-weighted geometric albedo --- an effective phase integral --- is $\sim$1.5--1.6, within $\sim$10\% of our 1D values for the same cases ($\sim$1.55--1.7). The GCM Bond albedos are themselves higher than ours at the same production rate (e.g., 0.57 compared to 0.44 at 3000$\times$ solar metallicity and $10^{-10}$ g cm$^{-2}$ s$^{-1}$ for our fiducial $K_{zz}$), as the GCMs adopt a single representative haze profile with opacity scaled by the production rate, rather than self-consistently computing the haze size distribution.

\section{Haze Size Distributions for Charged Hazes} \label{app:charged_haze}

\begin{figure*}
    \centering
    \includegraphics[width=\linewidth]{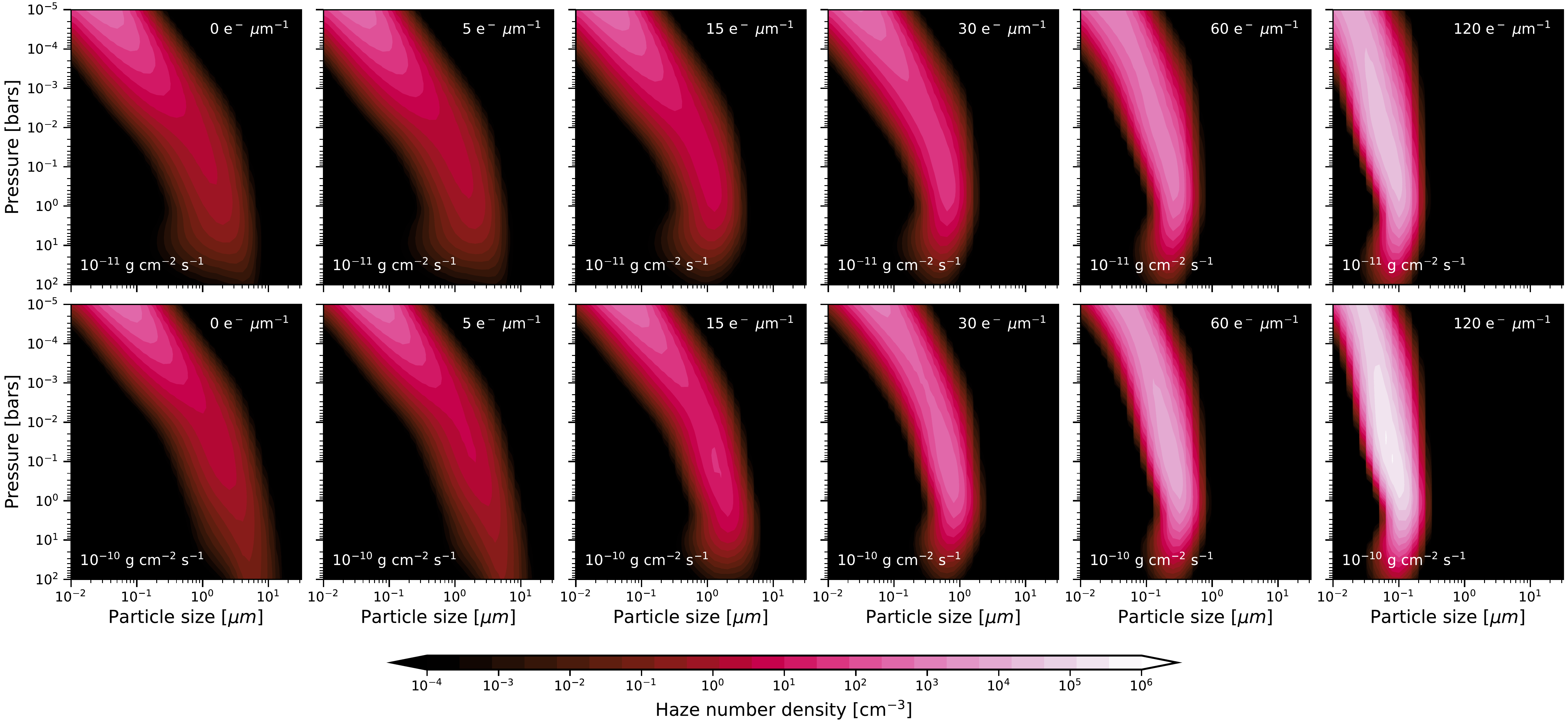}
    \caption{Haze number density as a function of particle size and pressure for our 3000$\times$ solar, 0.1$\times$ $K_{zz}$ simulations with haze charges of 0, 5, 15, 30, 60, and 120 e$^-$ $\mu$m$^{-1}$ (left to right; see upper right of each panel), at haze production rates of $10^{-11}$ (top) and $10^{-10}$ (bottom) g cm$^{-2}$ s$^{-1}$ (see lower left of each panel), averaged over the final five saved timesteps.}
    \label{fig:charged_haze_psd}
\end{figure*}

We show the haze particle size distributions for our charged-haze simulations (Section~\ref{sec:haze_charging}) in Figure~\ref{fig:charged_haze_psd}, averaged over the final five saved timesteps. For charges of $\sim$5 e$^-$ $\mu$m$^{-1}$, the size distributions are nearly identical to those of our uncharged models. As the Coulomb barrier parameter scales with particle size, coagulation between the largest particles is suppressed first, such that moderate charges primarily truncate the growth of particles in the deeper atmosphere. At a charge of 30 e$^-$ $\mu$m$^{-1}$, for example, the effective radius at 1 bar decreases from $\sim$2.4 to $\sim$0.7 $\mu$m for a haze production rate of $10^{-11}$ g cm$^{-2}$ s$^{-1}$, and from $\sim$4.0 to $\sim$0.9 $\mu$m for $10^{-10}$ g cm$^{-2}$ s$^{-1}$, while the effective radius in the reflecting layer near $10^{-3}$ bar decreases more modestly, from $\sim$0.4 to $\sim$0.3 $\mu$m and from $\sim$0.8 to $\sim$0.4 $\mu$m, respectively. At higher charges, coagulation is suppressed throughout the atmosphere, and at 120 e$^-$ $\mu$m$^{-1}$ the haze particles remain $\lesssim$0.1 $\mu$m at all pressures, with correspondingly higher number densities.

%% For this sample we use BibTeX plus aasjournalv7.bst to generate the

\bibliography{sample7}{}
\bibliographystyle{aasjournalv7}



\end{document}